%% file: pasguide.tex
\pdfoutput=1
\RequirePackage{fix-cm}
\RequirePackage{amsmath}
\RequirePackage{xcolor}
\documentclass{pas}

\usepackage{multirow}
\usepackage{orcidlink}
\usepackage{lastpage}
\graphicspath{{./}}
\hypersetup{
  pdftitle={Controlled Simulation of Global 21-cm Signal Recovery Using SKA-Low Short-Spacing Interferometry},
  pdfauthor={Feiyu Zhao, Yanbin Yang, Quan Guo, Qian Zheng, and Xiang-ping Wu},
  pdfkeywords={H I line emission, reionisation, early universe, radio interferometry, astronomical simulations, astronomy data analysis}
}
\begin{document}

\lefttitle{Publications of the Astronomical Society of Australia}
\righttitle{Zhao et al.}

\jnlPage{1}{\pageref{LastPage}}
\jnlDoiYr{2026}
\doival{}
\renewcommand{\doitext}{}

\articletitt{Research Paper}

\title{Controlled Simulation of Global 21-cm Signal Recovery Using SKA-Low Short-Spacing Interferometry}

\author{\gn{Feiyu} \sn{Zhao}$^{1}$\orcidlink{0000-0003-1629-6021}, \gn{Yanbin} \sn{Yang}$^{1,3}$, \gn{Quan} \sn{Guo}$^{2}$\orcidlink{0000-0003-2858-5090}, \gn{Qian} \sn{Zheng}$^{2}$\orcidlink{0000-0001-5345-6050} and \gn{Xiang-ping} \sn{Wu}$^{4}$}

\affil{$^1$Shanghai Astronomical Observatory, Chinese Academy of Sciences, 80 Nandan Road, Shanghai 200030, China}
\affil{$^2$State Key Laboratory of Radio Astronomy and Technology, 
   Shanghai Astronomical Observatory, Chinese Academy of Sciences, 80 Nandan Road, Shanghai 200030, China}
\affil{$^3$University of Chinese Academy of Sciences, No. 1 Yanqihu East Road, Beijing 101408, China}
\affil{$^4$National Astronomical Observatories, 20A Datun Road, Beijing, China}

\corresp{Feiyu Zhao, Email: zhaofy@shao.ac.cn; Quan Guo, Email: guoquan@shao.ac.cn; Qian Zheng, Email: qzheng@shao.ac.cn}

% \history{(Received xx xx xxxx; revised xx xx xxxx; accepted xx xx xxxx)}

\begin{abstract}
We investigate the recovery of the sky-averaged 21-cm signal using
short-spacing cross-correlations within a simulated 256-element
Square Kilometre Array (SKA)-Low
station. One day of drift-scan visibilities is generated using
frequency-dependent Global Sky Model (GSM2016) skies and a numerical
isolated-element SKA Log-periodic Antenna (SKALA)~4.1 beam.
Selected short-baseline visibilities are projected onto
the simulated response to a uniform sky, producing one monopole-equivalent
temperature for each time sample, frequency channel, and co-polarisation
product. Foreground and global-signal templates are then jointly fitted
using generalised least squares.

Matched-model simulations and Monte Carlo tests verify unbiased signal
recovery and correctly propagated thermal uncertainties. Within the tested
model family, a finite \textsc{globalemu} template bank relaxes the
assumption of a uniquely known signal shape. Controlled tests show that
foreground and beam modelling errors can strongly bias the recovered
signal, that baseline-correlated noise requires covariance propagation,
and that coherent additive contamination can mimic a global signal. These
results provide a controlled reference analysis for assessing
model-dependent systematics in short-spacing global-signal recovery.
\end{abstract}


\maketitle

\section{Introduction}
\label{sect:intro}

The redshifted 21-cm signal from neutral hydrogen during the Cosmic Dawn (CD) and the Epoch of Reionisation (EoR) falls in the low-frequency radio band, roughly 50--200\,MHz, and is widely regarded as one of the most promising probes of the early Universe. At the same time, it is expected to be extremely faint, lying four to five orders of magnitude below the dominant astrophysical foregrounds \citep{furlanetto2006cosmology}. Current observational strategies may be grouped into three broad classes: statistical measurements with radio interferometers, tomographic imaging with radio interferometers, and single-antenna measurements of the global (sky-averaged) 21-cm spectrum. In all three cases, progress depends critically on foreground control, accurate instrumental calibration, and robust low-frequency analysis pipelines.

The Square Kilometre Array (SKA; \citealt{koopmans2015cosmic}) is a major future facility for CD/EoR studies. Its science programme includes both deep observations of selected fields and large-area surveys aimed at constraining the redshifted 21-cm signal statistically. Existing pathfinders, including the Murchison Widefield Array (MWA; \citealt{barry2019improving}), the Low Frequency Array (LOFAR; \citealt{mertens2020improved}), the Giant Metrewave Radio Telescope (GMRT; \citealt{paciga2013simulation}), and the 21 Centimeter Array (21CMA; \citealt{zheng2016}), have so far focused mainly on statistical detection. Direct tomographic imaging remains sensitivity-limited, while data reduction, calibration fidelity, and observing strategy continue to be central challenges \citep{shaw2023probing,munshi2024nenufar,2023MNRAS.521.5120K,2020JAI.....950008D,2021MNRAS.500.2264H}.

Single-element radiometers targeting the global signal include the
Experiment to Detect the Global EoR Signature (EDGES; \citealt{bowman2008toward}),
Sonda Cosmol\'ogica de las Islas para la Detecci\'on de Hidr\'ogeno Neutro
(SCI-HI; \citealt{voytek2014probing}), the Broadband Instrument for Global
Hydrogen Reionisation Signal (BIGHORNS; \citealt{sokolowski2015bighorns}),
the Large-Aperture Experiment to Detect the Dark Ages (LEDA;
\citealt{bernardi2015foreground}), Shaped Antenna measurement of the background
Radio Spectrum (SARAS; \citealt{patra2013saras}), Probing Radio Intensity at
High-Z from Marion (PRIZM; \citealt{philip2019probing}), and the Radio Experiment
for the Analysis of Cosmic Hydrogen (REACH; \citealt{de2022reach}).
EDGES reported an absorption profile centred near \(78~\mathrm{MHz}\) with a best-fitting amplitude of approximately \(0.5~\mathrm{K}\) \citep{bowman18}. SARAS~3 did not detect this profile in its observing band \citep{singh2022saras3}, and a joint astrophysical interpretation of the two results strongly constrains the corresponding signal models \citep{bevins2022astrophysical}. Independent observing strategies are therefore well motivated. For SKA-Low, one such possibility is a dedicated total-power configuration using supplementary outrigger antennas \citep{2023Rao}.

Further efforts include the Mapper of the Intergalactic Medium Spin
Temperature (MIST; \citealt{monsalve2024mist}), Global Imprints from Nascent
Atoms to Now (GINAN; \citealt{mckay2026ginan}), and the Electromagnetically
Isolated Global Signal Estimation Platform (EIGSEP; \citealt{bye2026eigsep}).
Their different instrumental and calibration strategies provide complementary
tests of the systematics affecting global-signal measurements.

A complementary route is to recover the global signal interferometrically. For sufficiently short baselines, the beam-weighted response to a sky monopole can remain non-zero, although chromatic beam--sky coupling and angular foreground structure introduce severe contamination that must be modelled or mitigated \citep{vedantham2015lunar,presley2015measuring,singh2015detection,2023ApJ...945..109Z}. In a physically complete receiver, however, monopole sensitivity, crosstalk, and correlated thermal noise from dissipative elements cannot in general be varied independently \citep{venumadhav2016}. Prototype and pathfinder studies have begun to test components of this approach.
The All-Sky SignAl Short-Spacing INterferometer (ASSASSIN) programme on
the Engineering Development Array-2 (EDA-2) recovered the expected smooth Galactic foreground from real data and investigated calibration, beam modelling, and baseline selection \citep{mckinley2020all}.
The Short spacing Interferometer Telescope probing cosmic dAwn and epoch
of ReionisAtion (SITARA) examined system design, receiver-noise coupling, and calibration in a simplified short-spacing prototype \citep{thekkeppattu2022system}; its time-series data were later analysed using singular-spectrum methods \citep{thekkeppattu2023singular}. More recently,
the Short-spacing Interferometer Array for Global 21-cm Signal Detection
(SIGMA) has been proposed as a purpose-built short-spacing interferometer aimed at the Cosmic-Dawn absorption band \citep{SIGMA_RAA}.

In this work, we present a controlled station-level assessment of global
21-cm signal recovery with SKA-Low short-spacing interferometry. We use
\textsc{oskar} to simulate one day of cross-correlation visibilities from the
256 elements of a single station, adopting frequency-dependent
Global Sky Model (GSM2016) skies
and a numerical isolated-element SKA Log-periodic Antenna (SKALA) 4.1
beam. Selected short-baseline
visibilities are projected onto the simulated response to a uniform
$1~\mathrm{K}$ sky, producing a time--frequency--polarisation cube of
monopole-equivalent temperatures. Global-signal spectra are propagated through
the same response, while thermal noise is sampled using the covariance obtained
from the radiometer model; no noisy visibility files are required. We validate
the resulting joint-time generalised least-squares (GLS) extraction in the matched limit, compare it with
visibility-domain and collapsed-spectrum estimators, and quantify its behaviour
under controlled signal, foreground, beam, correlated-noise, and
additive-contamination mismatches. The purpose is not to forecast the performance of a
fully coupled SKA-Low station, but to establish a controlled transfer-function
baseline and identify the assumptions to which the recovered signal is most
sensitive. Section~\ref{principles} summarises the short-baseline monopole
response, Section~\ref{Simulation} describes the simulations,
Section~\ref{sec:method} presents the reduction and extraction method,
Section~\ref{sec:results} reports the validation and robustness results,
Section~\ref{sec:discussion} discusses the implications and limitations, and
Section~\ref{sec:conclusions} presents our conclusions.

The reference sky visibilities are noiseless and perfectly calibrated;
thermal noise is subsequently added at the reduced-temperature level. The
analysis therefore establishes conditional recovery under a specified
instrument response, not an observational sensitivity forecast for the
real, electromagnetically coupled station.

\section{Principles}
\label{principles}

For a baseline vector $\boldsymbol b$, we adopt the following
idealised, uncoupled-element measurement equation:
\begin{equation}
\begin{aligned}
V(\boldsymbol b,t,\nu)
={}&
\int_{4\pi}
A(\hat{\boldsymbol s},t,\nu)
T_{\rm b}(\hat{\boldsymbol s},\nu)
\\
&\times
\exp\!\left[
-2\pi \mathrm{i}
\frac{\boldsymbol b(t)\!\cdot\!\hat{\boldsymbol s}}{\lambda}
\right]
{\rm d}\Omega
+n(t,\nu),
\end{aligned}
\label{eq:visibility_general}
\end{equation}
where $T_{\rm b}$ is the sky brightness temperature and $n$ is
additive noise. The complex response $A$, with units of
$\mathrm{Jy\,sr^{-1}\,K^{-1}}$, includes the element beam, the
brightness-temperature-to-flux conversion, and the normalisation
used in the simulation. Equation~\eqref{eq:visibility_general} is
the standard wide-field interferometric measurement equation
\citep{thompson2017interferometry}.

We use a common isolated-element pattern and assume perfect calibration
as an idealised reference. Mutual coupling can alter both the sky response
and receiver-noise correlations in closely spaced arrays
\citep{venumadhav2016,thekkeppattu2022system}. Its neglect has not been
validated for the dense station considered here; the kernel and recovery
results are therefore conditional on the uncoupled approximation.
A self-consistent treatment of mutual coupling is left for future work.

We decompose the sky brightness into its angular mean and an
anisotropic component,
\begin{equation}
T_{\rm b}(\hat{\boldsymbol s},\nu)
=
\overline T(\nu)
+\delta T(\hat{\boldsymbol s},\nu),
\qquad
\int_{4\pi}\delta T\,{\rm d}\Omega=0,
\label{eq:sky_decomp}
\end{equation}
where
$\overline T=(4\pi)^{-1}\int T_{\rm b}\,{\rm d}\Omega$.
The visibility then becomes
\begin{equation}
V(\boldsymbol b,t,\nu)
=
K(\boldsymbol b,t,\nu)\,\overline T(\nu)
+V^{\rm ang}(\boldsymbol b,t,\nu)
+n(t,\nu),
\label{eq:split}
\end{equation}
where $V^{\rm ang}$ is the contribution from the angular structure
of the sky, and
\begin{equation}
K(\boldsymbol b,t,\nu)
\equiv
\int_{4\pi}
A(\hat{\boldsymbol s},t,\nu)
\exp\!\left[
-2\pi \mathrm{i}
\frac{\boldsymbol b(t)\!\cdot\!\hat{\boldsymbol s}}{\lambda}
\right]
{\rm d}\Omega
\label{eq:global_kernel}
\end{equation}
is the response to a spatially uniform brightness temperature. It
has units of $\mathrm{Jy\,K^{-1}}$, so a uniform global 21-cm
signal contributes
$V^{21}=K T_{21}(\nu)$.

We evaluate the kernel numerically using a dedicated
\textsc{oskar} simulation of a spatially uniform $1~\mathrm{K}$
sky:
\begin{equation}
K^{\rm num}(\boldsymbol b,t,\nu)
\equiv
\frac{V^{1\mathrm{K}}(\boldsymbol b,t,\nu)}
     {1~\mathrm{K}}.
\label{eq:numerical_monopole_kernel}
\end{equation}
The kernel and foreground visibilities use the same telescope and beam
configuration. The accuracy of using a common kernel over the drift scan is
tested in
Section~\ref{subsec:monopole_response}.

\begin{figure}[t]
  \centering
  \includegraphics[width=\columnwidth]
  {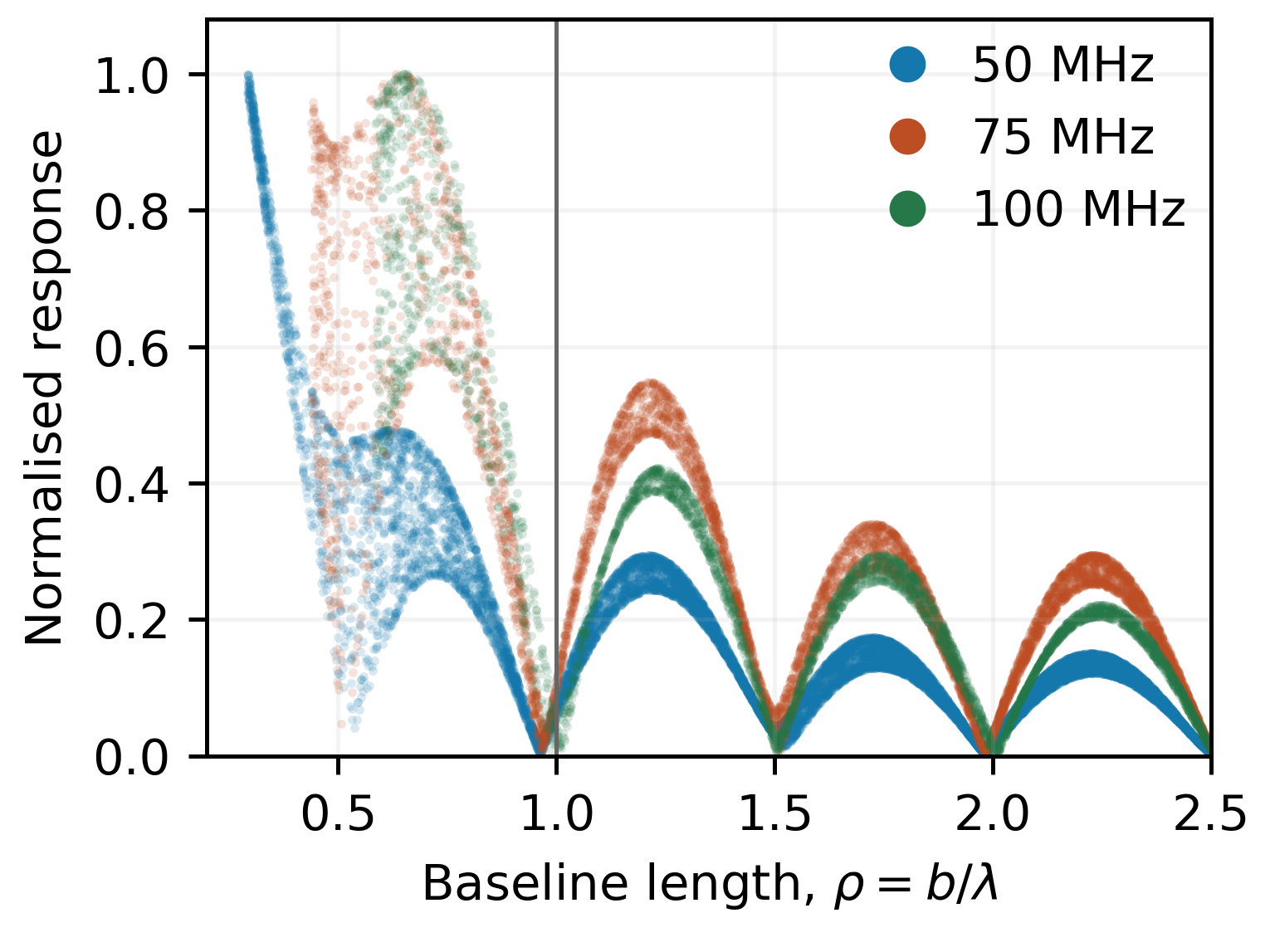}
  \caption{Normalised numerical monopole response as a function of
  $\rho=|\boldsymbol b|/\lambda$ at 50, 75, and 100 MHz. Each point
  represents one cross-correlation baseline and is normalised by
  the maximum response at that frequency. The spread at fixed
  $\rho$ reflects differences in baseline orientation and element
  response. The vertical line shows the reference selection
  $\rho_{\max}=1$ used in the analysis.}
  \label{fig:baseline_response_rho}
\end{figure}

The baseline length in wavelength units is
\begin{equation}
\rho(\nu)
\equiv
\frac{|\boldsymbol b|}{\lambda}
=
\frac{|\boldsymbol b|\nu}{c}.
\label{eq:rho_definition}
\end{equation}
Short baselines generally retain a larger response to a uniform sky
because the interferometric phase varies less across the visible
sky. However, the response also depends on baseline orientation,
frequency, and the element beam
\citep{presley2015measuring,mckinley2020all}. We therefore treat
the baseline cutoff as an analysis choice and examine its effect in
Section~\ref{subsec:analysis_choices}.
Figure~\ref{fig:baseline_response_rho} shows the numerical monopole response
at three representative frequencies.

Physical baseline length is not the only measure of wide-field
large-scale sensitivity: its projection towards a sky direction becomes
shorter near the horizon along the baseline orientation. This
foreshortening contributes to diffuse-sky sensitivity even on longer
baselines \citep{thyagarajan2015widefield}. We retain the full angular
response in the simulation rather than treating the wavelength cut as a
sharp boundary in angular sensitivity.

Short baselines can be sensitive to the sky monopole, but they also
respond to angular structure in the foreground. At low frequencies,
this foreground contribution can greatly exceed the visibility
produced by the global 21-cm signal. Projecting the data onto
$K^{\rm num}$ therefore does not directly yield the sky-averaged
temperature. Instead, it gives a \emph{monopole-equivalent
temperature}: the component of the measured visibility associated
with the adopted uniform-sky response. The foreground contribution
must be modelled jointly with the global signal.

In a physical multi-element receiver, the uniform-sky response,
inter-element crosstalk, and correlated thermal noise from
dissipative elements are related
\citep{venumadhav2016}. The kernel used here describes the sky
response of the adopted isolated-element model; coupled receiver
effects are outside the scope of the present simulations.

\section{Simulation}
\label{Simulation}

We simulate short-spacing interferometric observations using the 256 antenna
elements of a single SKA-Low station. The data consist of cross-correlations
between distinct element pairs within the station footprint. Baselines are
selected using the dimensionless length $\rho$ defined in
Equation~\eqref{eq:rho_definition}; the value of $\rho_{\max}$ used in each
analysis is specified in Section~\ref{sec:method}.

We use \textsc{oskar} version 2.11.1%
\footnote{\url{https://github.com/OxfordSKA/OSKAR}} to
generate a 24-hour drift scan from $50$ to $100~\mathrm{MHz}$, with
$1~\mathrm{MHz}$ channel spacing and $240~\mathrm{s}$ time resolution. Each integer frequency is simulated separately, and the resulting data set contains 51 frequency channels and 360 time samples, all of which are used in the subsequent analysis.

The simulations are performed in double precision. We retain only
cross-correlations between distinct elements and analyse the XX and YY
products; autocorrelations and cross-hand products are not part of the science
data vector. This represents an assumed station-level correlator output rather
than a description of the current SKA-Low signal chain. The 256-element station
has $32\,640$ interferometric baselines.

The configured station location is longitude $116.7644482^\circ$ E, latitude
$26.82472208^\circ$ S, and altitude $374.0~\mathrm{m}$ in Western Australia.
The observation starts at 2025-08-01 00:00:00 Coordinated Universal Time (UTC)\@. The element response
remains fixed in the local frame with its maximum at zenith, and the
correlator phase centre is fixed at the local zenith throughout the drift
scan.

The raw science visibilities generated with \textsc{oskar} contain the
foreground only and are noiseless. The global signal is subsequently injected
through the validated numerical monopole kernel, and thermal noise is added
after propagation to the reduced-temperature domain.

\begin{figure}[t]
  \centering
  \includegraphics[width=\columnwidth]{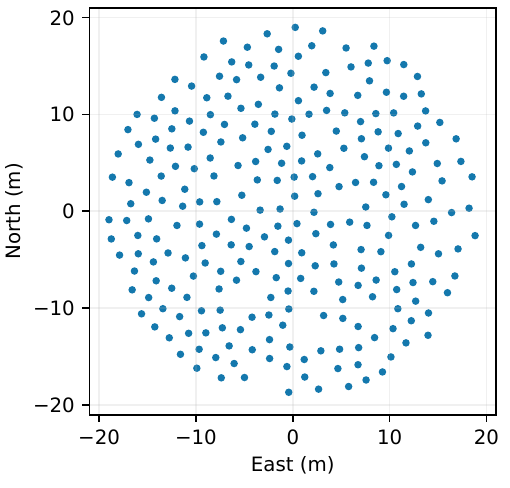}
    \caption{Layout of the simulated SKA-Low station. The positions of the
    256 elements are taken from the public Square Kilometre Array Observatory (SKAO)
    randomised 38-m station-layout set \citep{SKAO2019SimDatasets}.
    The positions are shown in local East--North coordinates.}
  \label{fig:station_layout}
\end{figure}

Figure~\ref{fig:station_layout} shows the adopted station footprint.

\subsection{Instrument}
\label{subsec:instrument_model}

The antenna element used in this work is SKALA~4.1
\citep{bolli2020skala,kyriakou2023suppresion}, a wideband dual-polarised
element developed for SKA-Low. We use isolated-element far-field patterns
calculated with the Altair Feko electromagnetic solver%
\footnote{\url{https://altair.com/electromagnetics-applications}}.
The patterns are sampled at $1~\mathrm{MHz}$ intervals from 50 to
$100~\mathrm{MHz}$ and imported into \textsc{oskar} through spherical-wave
expansion files.

The same isolated-element pattern is assigned to every station position with
the nominal X/Y receptor orientations. The simulation therefore assumes
identical, uncoupled elements and does not include position-dependent
embedded-element patterns, manufacturing variations, or mutual coupling. The
implications of this approximation are discussed in
Section~\ref{principles}, and controlled response perturbations are considered
separately in the Results.

\begin{figure}[t]
  \centering
  \includegraphics[width=0.55\columnwidth]{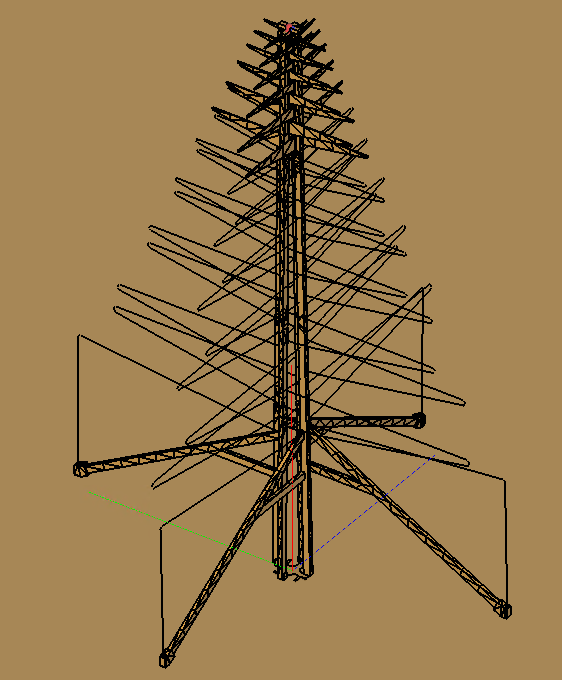}
  \caption{Geometry of the SKALA~4.1 antenna element used to generate the
  isolated-element response.}
  \label{fig:skala_geometry}
\end{figure}

\begin{figure}[t]
  \centering
  \includegraphics[width=\columnwidth]{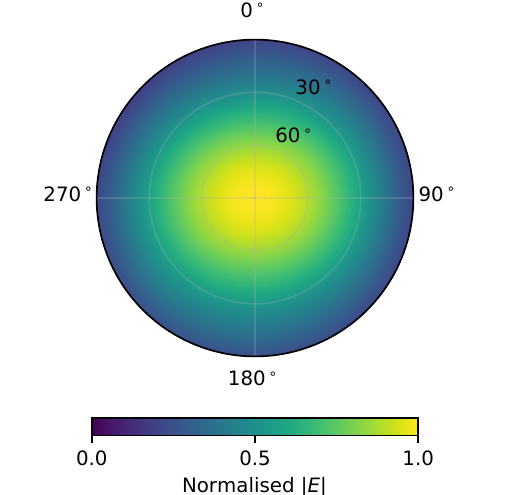}
  \caption{Example upper-hemisphere isolated-element SKALA~4.1
  voltage-pattern magnitude at $50~\mathrm{MHz}$, shown on a normalised linear
  scale.}
  \label{fig:element_beam}
\end{figure}

The SKALA~4.1 geometry and an example numerical beam are shown in
Figures~\ref{fig:skala_geometry} and~\ref{fig:element_beam}.

\begin{figure}[t]
  \centering
  \includegraphics[width=\columnwidth]{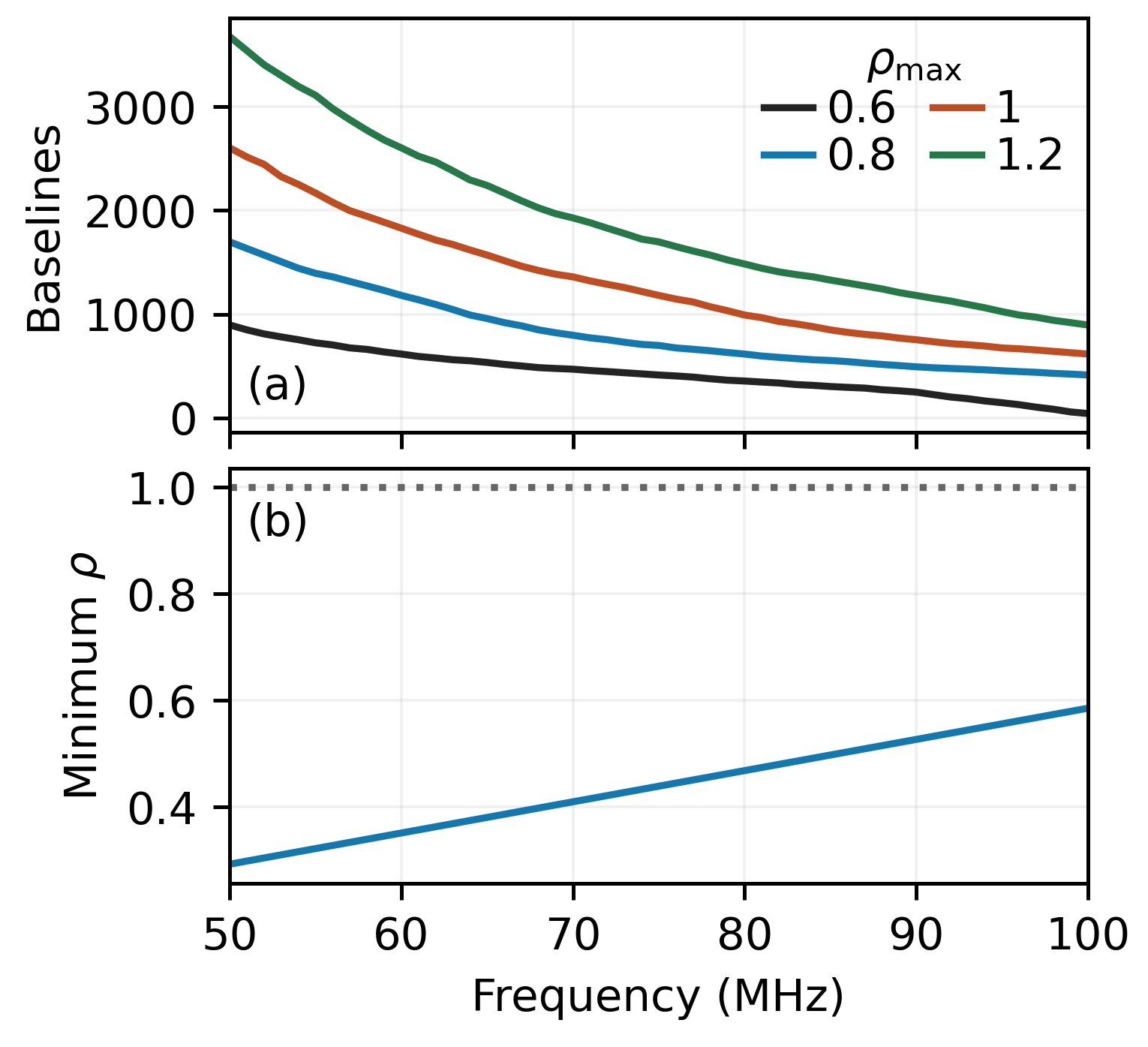}
  \caption{Frequency dependence of the short-baseline selection. Panel (a)
  shows the number of baselines retained for different values of
  $\rho_{\max}$, and panel (b) shows the shortest baseline length expressed in
  wavelengths.}
  \label{fig:short_baseline_statistics}
\end{figure}

Because a cut in $\rho$ corresponds to a frequency-dependent physical length,
the number of retained baselines changes across the band even though the
station layout is fixed. Figure~\ref{fig:short_baseline_statistics} summarises
this behaviour.

\subsection{Foreground model}
\label{subsec:sky_model}

We model the diffuse Galactic foreground using the updated Global Sky Model,
GSM2016 \citep{zheng2017gsm2016}. Rather than scaling a single reference map
across the band with a uniform spectral index, we evaluate a frequency-specific
GSM2016 brightness-temperature map for every simulated channel. Each map is
transformed to equatorial coordinates and represented on a
Hierarchical Equal Area isoLatitude Pixelisation (HEALPix) grid
\citep{gorski2005healpix} with $N_{\rm side}=256$.

The foreground supplied to \textsc{oskar} in channel $\nu_i$ is
\begin{equation}
  T_i(\hat{\boldsymbol n})
  =T_{\rm GSM2016}(\hat{\boldsymbol n},\nu_i),
  \qquad
  \nu_i=50,51,\ldots,100~\mathrm{MHz}.
\end{equation}
Each map is used in a separate single-channel simulation, so no additional
spectral scaling is applied within \textsc{oskar}. This procedure retains the
spatially varying spectral behaviour represented by GSM2016. The foreground is assumed to be unpolarised, and no separate point-source catalogue is added.

\subsection{Global 21-cm signal models}
\label{subsec:eor_model}

We represent the sky-averaged 21-cm signal as an unpolarised, spatially uniform
brightness-temperature spectrum, $T_{21}(\nu)$. Signal spectra are generated
with \textsc{globalemu} \citep{bevins2021}, using the emulator trained on the
\textsc{21cmGEM} simulation set \citep{cohen2020}. Its seven input parameters
are ordered as
\begin{equation}
  \boldsymbol\phi=
  (f_\star,V_c,f_X,\tau_{\rm CMB},\alpha,\nu_{\min},R_{\rm mfp}).
  \label{eq:globalemu_parameters}
\end{equation}
Here $f_\star$ is the star-formation efficiency, $V_c$ the minimum
halo circular velocity, $f_X$ the X-ray efficiency, $\tau_{\rm CMB}$ the
cosmic microwave background (CMB) optical depth, $\alpha$ the X-ray spectral
index, $\nu_{\min}$ the minimum X-ray photon energy, and $R_{\rm mfp}$ the
ionising-photon mean free path. The units of $V_c$, $\nu_{\min}$, and
$R_{\rm mfp}$ are $\mathrm{km\,s^{-1}}$, keV, and comoving Mpc
(cMpc), respectively.

For the matched-model validation in Section~\ref{sec:matched_validation}, we
select four benchmark templates spanning a range of absorption depths and
shapes. Three \textsc{globalemu} parameter points are listed in
Table~\ref{tab:eor_templates}. These are validation spectra rather than
constraints on high-redshift astrophysics. The first is inspired by the
standard atomic-cooling case of \citet{cohen2017}. The benchmarks do not restrict the signal
populations used in the subsequent template-bank and mismatch experiments.

\begin{table*}[t]
  \centering
  \caption{Benchmark \textsc{globalemu} templates used for matched-model
  validation. The quoted troughs are measured from the generated spectra.}
  \label{tab:eor_templates}
  \begin{tabular}{lccccccccc}
    \hline
    Template & $f_\star$ & $V_c$ & $f_X$ & $\tau_{\rm CMB}$ & $\alpha$
    & $\nu_{\min}$ & $R_{\rm mfp}$ & $\nu_{\rm trough}$
    & $T_{\rm trough}$ \\
    & & $(\mathrm{km\,s^{-1}})$ & & & & (keV) & (cMpc) & (MHz) & (mK) \\
    \hline
    Standard-inspired & 0.05 & 16.5 & 1  & 0.066 & 1.5 & 1.0 & 50 & 73.6 & $-149.7$ \\
    Moderate          & 0.01 & 10.0 & 5  & 0.055 & 1.5 & 1.0 & 30 & 77.6 & $-100.0$ \\
    Shallow           & 0.10 & 50.0 & 10 & 0.055 & 1.5 & 0.2 & 30 & 79.8 & $-51.0$  \\
    \hline
  \end{tabular}
\end{table*}

The fourth template is the flattened-Gaussian profile used to describe the
reported EDGES Low-Band feature \citep{bowman18},
\begin{equation}
\label{eq:flattened_gaussian}
\begin{split}
  T_{21}(\nu) &=-A\,
  \frac{1-\exp[-\tau_{\rm f}\exp(B)]}{1-\exp(-\tau_{\rm f})},\\
  B&=\frac{4(\nu-\nu_0)^2}{w^2}
  \ln\!\left[-\frac{1}{\tau_{\rm f}}
  \ln\!\left(\frac{1+e^{-\tau_{\rm f}}}{2}\right)\right].
\end{split}
\end{equation}
We adopt $A=0.520~\mathrm{K}$, $\nu_0=78.3~\mathrm{MHz}$,
$w=20.7~\mathrm{MHz}$, and $\tau_{\rm f}=7$. This empirical profile is used
only as a high-amplitude shape benchmark and is not represented by the
standard-astrophysics \textsc{globalemu} training set \citep{cohen2020}.

\begin{figure}[t]
  \centering
  \includegraphics[width=\columnwidth]{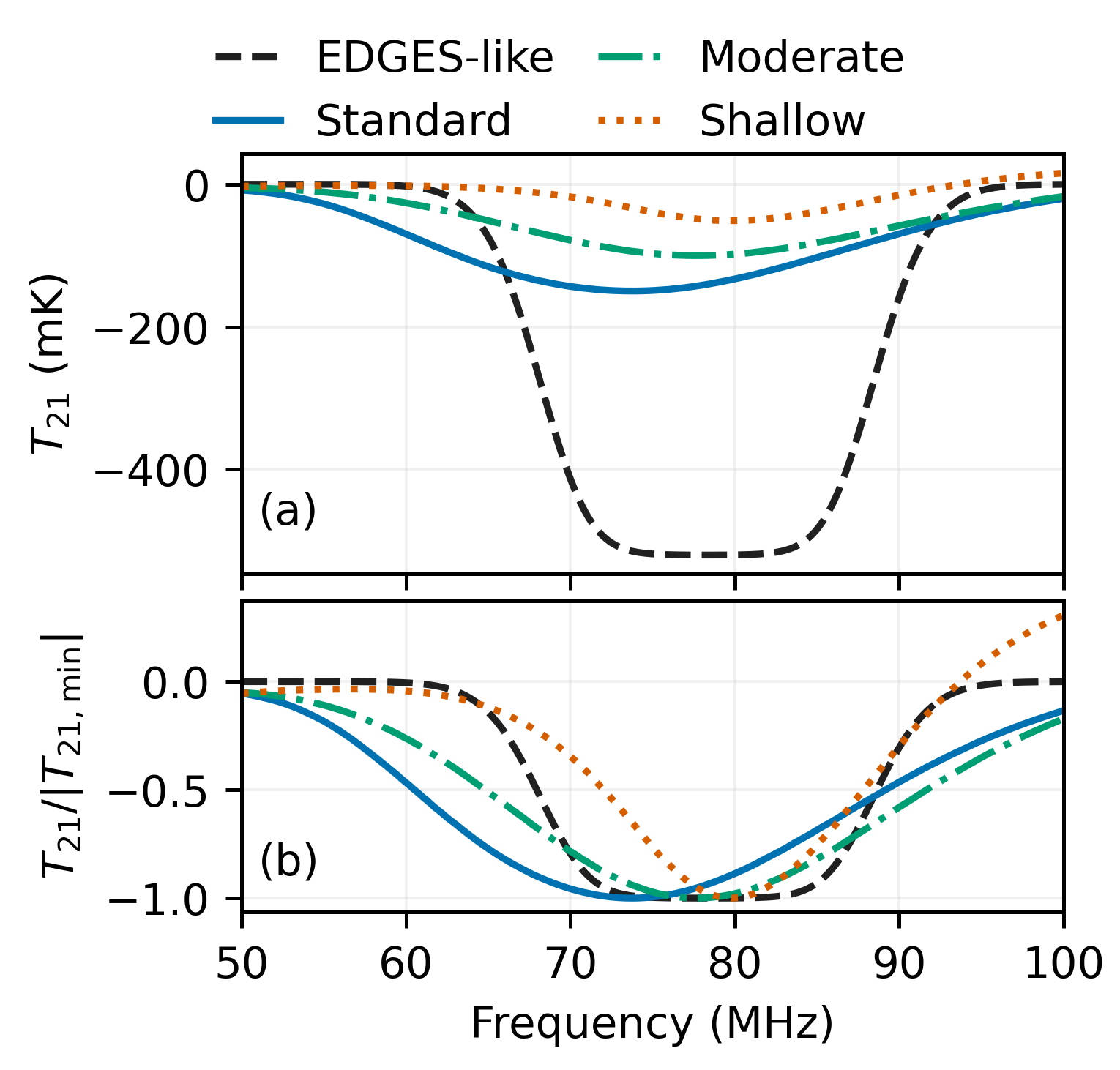}
  \caption{Benchmark global 21-cm signal templates used for matched-model
  validation. Panel (a) shows the native brightness-temperature spectra,
  while panel (b) shows each spectrum normalised by the magnitude of its
  absorption minimum, highlighting differences in spectral shape. All
  templates are evaluated over the full fitted band from
  $50$ to $100~\mathrm{MHz}$.}
  \label{fig:eor_template_suite}
\end{figure}

The \textsc{globalemu} output is converted from mK to K and sampled on the
$1~\mathrm{MHz}$ simulation grid from 50 to $100~\mathrm{MHz}$. Figure~\ref{fig:eor_template_suite}
shows the four validation templates and their unit-depth normalisations.

\subsection{Thermal noise}
\label{subsec:noise_model}

We construct an idealised thermal-noise model based on the radiometer
equation. Noise realisations are generated in the reduced-temperature
domain, after analytic propagation of the visibility covariance through
the fixed linear compression. This avoids storing a large noisy visibility
dataset for every realisation while retaining the propagated Gaussian
distribution. The assumptions and independent propagation checks are
specified in Section~\ref{subsec:fit_diagnostics}.
Following \citet{sokolowski2022sensitivity}, we write
$T_{\rm sys}=T_{\rm ant}+T_{\rm rx}$. For each linear receptor
$q\in\{X,Y\}$, the beam-weighted antenna temperature is estimated from
separate \textsc{oskar} autocorrelation calculations,
\begin{equation}
  T_{{\rm ant},q}(t,\nu)
  =
  \frac{
    \left\langle V^{\rm auto}_{{\rm FG},q}(a,t,\nu)\right\rangle_a
  }{
    \left\langle V^{\rm auto}_{1{\rm K},q}(a,t,\nu)\right\rangle_a
  }
  (1~\mathrm{K}),
\end{equation}
where $a$ indexes the 256 elements and
$V^{\rm auto}_{1{\rm K},q}$ is the response to a spatially uniform
$1~\mathrm{K}$ sky. The autocorrelations are used only to determine the noise
scale and are not included in the science data vector.

The system temperature is
\begin{equation}
  T_{{\rm sys},q}(t,\nu)
  =T_{{\rm ant},q}(t,\nu)+T_{\rm rx}.
\end{equation}
We adopt the frequency-independent fiducial value
$T_{\rm rx}=40~\mathrm{K}$ used by \citet{romeo2018}. This is a reference
normalisation rather than a model of the realised receiver temperature.

For the thermal-noise normalisation, we adopt the following reference
collecting area per antenna:
\begin{equation}
  A_0
  =\frac{419\,000~\mathrm{m^2}}{131\,072}
  \simeq3.20~\mathrm{m^2}.
\end{equation}
This value is obtained by dividing the published total collecting area by
the total number of antennas and retaining the three significant figures of
the quoted collecting area.\footnote{SKA Observatory, ``SKA-Low'':
\url{https://www.skao.int/en/explore/telescopes/ska-low}.}
Here we use \(A_0\) as a scalar approximation to \(A_{\rm eff}\).
Consequently, the reported thermal uncertainty scales approximately as
$\sigma_A\propto(T_{\rm sys}/A_{\rm eff})/
\sqrt{\Delta\nu\,\tau}$. All tolerances quoted in units of $\sigma_A$ inherit
this reference noise normalisation and should not be interpreted as SKA-Low
engineering requirements.

The corresponding system-equivalent flux density (SEFD) is
\begin{equation}
  \mathrm{SEFD}_q(t,\nu)
  =\frac{2k_{\rm B}T_{{\rm sys},q}(t,\nu)}{A_0}
  \times 10^{26}
  \quad [\mathrm{Jy}],
\end{equation}
and, under the weak-correlation radiometer approximation, the
root-mean-square (RMS) of either
the real or imaginary component of an XX or YY visibility is
\begin{equation}
  \sigma_q(t,\nu)
  =\frac{\mathrm{SEFD}_q(t,\nu)}
  {\sqrt{2\,\Delta\nu\,\tau}},
\end{equation}
with $\Delta\nu=1~\mathrm{MHz}$ and $\tau=240~\mathrm{s}$. The real and
imaginary components are modelled as independent Gaussian variables with
equal variance.

The visibility-level variance is propagated through
Equation~\eqref{eq:temperature_estimator}, yielding
Equation~\eqref{eq:temperature_variance} for independent noise. The
$1~\mathrm{MHz}$ bandwidth sets the radiometer noise normalisation; the
reference foreground and monopole visibilities evaluate the sky at each
channel centre without an additional frequency integral.

\section{Analysis method}
\label{sec:method}

We analyse the simulated cross-correlation visibilities in two stages. First,
the selected short-baseline data are projected onto the numerical response of
the array to a spatially uniform sky. This produces one monopole-equivalent
temperature for each time, frequency, and co-polarisation. Second, the reduced
temperatures are fitted jointly with foreground and global-signal templates.
The matched analysis provides a controlled transfer-function reference;
departures from its foreground, signal, beam, and noise assumptions are tested
in the Results.

\subsection{Short-baseline selection and numerical response}
\label{subsec:monopole_response}

We use only cross-correlations between distinct elements. Autocorrelations and
cross-hand products are excluded from the science data vector, while XX and YY
are analysed separately. At each frequency, a baseline is retained when
\begin{equation}
  \rho_b(\nu)<\rho_{\max},
\end{equation}
where $\rho_b(\nu)$ is defined in Equation~\eqref{eq:rho_definition}.
Unless stated otherwise, we adopt $\rho_{\max}=1$ and analyse the
$50$--$100~\mathrm{MHz}$ band. Because the physical array layout is fixed,
the selected set of baselines varies with frequency.

The reduction uses the numerical response to a spatially uniform
$1~\mathrm{K}$ sky defined in
Equation~\eqref{eq:numerical_monopole_kernel}. The foreground simulation
contains 360 time samples, whereas the response is evaluated at a single
reference time $t_0$. We therefore use
\begin{equation}
  K^{(0)}_{b,p}(\nu)
  \equiv K^{\rm num}_{b,p}(t_0,\nu),
\end{equation}
throughout the fiducial analysis. Here $K^{(0)}_{b,p}$ is the complex
temperature-to-visibility response for baseline $b$ and co-polarisation
$p\in\{XX,YY\}$, with units of $\mathrm{Jy\,K^{-1}}$.

Independent uniform-sky \textsc{oskar} simulations at 24 hourly samples
show that using a single reference-time kernel introduces less than
$0.4~\mathrm{mK}$ of transfer error for a uniform $1~\mathrm{K}$ sky
over the drift scan. Using the response evaluated at each sampled time
recovers the input to numerical precision.

\subsection{Visibility-to-temperature compression}
\label{subsec:temperature_compression}

For each time--frequency--co-polarisation cell, we model the visibility of a
spatially uniform sky as
\begin{equation}
  V_{b,p}(t,\nu)
  =
  K^{(0)}_{b,p}(\nu)T_p(t,\nu)
  +n_{b,p}(t,\nu),
  \label{eq:visibility_scalar_model}
\end{equation}
where $T_p$ is real. For an arbitrary visibility field, the fitted coefficient
defines the monopole-equivalent temperature used in this work.

Let $\sigma_{b,p}(t,\nu)$ denote the RMS thermal noise in either the real or
imaginary component of the visibility. We assume that the two components have
equal variance and are mutually independent, and that the noise is independent
between baselines. The selected visibilities are then combined into a
monopole-equivalent temperature using the inverse-variance-weighted estimator
\begin{equation}
  \widehat T_p(t,\nu)
  =
  \frac{
  \operatorname{Re}\!\left[
  \displaystyle\sum_{b\in\mathcal{B}(\nu)}
  K^{(0)*}_{b,p}(\nu)V_{b,p}(t,\nu)/
  \sigma_{b,p}^{2}(t,\nu)
  \right]
  }{
  \displaystyle\sum_{b\in\mathcal{B}(\nu)}
  \left|K^{(0)}_{b,p}(\nu)\right|^{2}/
  \sigma_{b,p}^{2}(t,\nu)
  },
  \label{eq:temperature_estimator}
\end{equation}
with variance
\begin{equation}
  \sigma_{T,p}^{2}(t,\nu)
  =
  \left[
  \sum_{b\in\mathcal{B}(\nu)}
  \frac{
  \left|K^{(0)}_{b,p}(\nu)\right|^{2}
  }{
  \sigma_{b,p}^{2}(t,\nu)
  }
  \right]^{-1}.
  \label{eq:temperature_variance}
\end{equation}
This is a complex, noise-weighted fit of the measured visibilities to the
expected uniform-sky response
\citep{presley2015measuring,mckinley2020all}. Since $V$ and
$\sigma_{b,p}$ are in Jy and $K^{(0)}$ is in
$\mathrm{Jy\,K^{-1}}$, both $\widehat T_p$ and $\sigma_{T,p}$ are in K.

Replacing the real part in Equation~\eqref{eq:temperature_estimator} with the
imaginary part defines an orthogonal projection with the same thermal
variance. It has no response to a matched uniform signal and is used only as
a diagnostic; it is not included in the science fit.

For the anisotropic GSM2016 foreground, $\widehat T_p$ is the noise-weighted
projection of its visibility field onto $K^{(0)}$, rather than an unbiased
estimate of the true all-sky mean. We therefore construct the reduced
foreground template by applying the same baseline selection, weights, and
projection to the simulated foreground visibilities.

Substituting the noiseless GSM2016 foreground visibilities into
Equation~\eqref{eq:temperature_estimator} gives the numerical foreground
template explicitly:
\begin{equation}
  F_0(t,\nu,p)=
  \frac{\operatorname{Re}\!\left[
    \displaystyle\sum_{b\in\mathcal B(\nu)}
    K^{(0)*}_{b,p}V^{\rm FG}_{b,p}/\sigma_{b,p}^2
  \right]}{
    \displaystyle\sum_{b\in\mathcal B(\nu)}
    |K^{(0)}_{b,p}|^2/\sigma_{b,p}^2
  },
  \label{eq:foreground_response_definition}
\end{equation}
where $V^{\rm FG}_{b,p}(t,\nu)$ is the foreground-only visibility and the
time and frequency arguments inside the sums are suppressed for brevity.
The baseline selection, kernel, and thermal weights are identical to those
used for the data. Thus $F_0$ is the instrument-weighted response of the
GSM2016 map generated at each frequency, not an analytic power law or the
unweighted all-sky mean.

\subsection{Reduced data model}
\label{subsec:matched_gls}

The reduction produces one temperature for each time sample, frequency
channel, and polarisation product. The fiducial data set therefore contains
\begin{equation}
  N_{\rm data}
  =360\times51\times2
  =36\,720
\end{equation}
temperature measurements.

For each data cell, we use the matched reference model
\begin{equation}
  \widehat T_p(t,\nu)
  =
  A_{21}T_{21}(\nu)
  +
  a_{\rm FG}T_{{\rm FG},p}^{\rm GSM}(t,\nu)
  +
  n_p(t,\nu),
  \label{eq:matched_model}
\end{equation}
where $T_{21}(\nu)$ is the global-signal template selected in
Section~\ref{subsec:eor_model}, and
$T_{{\rm FG},p}^{\rm GSM}(t,\nu)\equiv F_0(t,\nu,p)$
is the reduced GSM2016 foreground template.
The latter is obtained by applying the same baseline selection, weighting,
and projection to the simulated foreground visibilities as to the data. It
therefore preserves the foreground variation across frequency and observing
time, including the difference between the XX and YY products.

The same values of $A_{21}$ and $a_{\rm FG}$ are fitted jointly to all
$36\,720$ measurements. The coefficient $a_{\rm FG}$ allows the overall
foreground normalisation to vary, while $A_{21}$ scales the global-signal
template. Each measurement is weighted according to its thermal-noise
uncertainty derived in Section~\ref{subsec:temperature_compression}. This
exact-template model provides a controlled reference for the mismatch tests
presented later.

The signal template retains its original brightness-temperature amplitude.
Thus $A_{21}$ is dimensionless, with $A_{21}=1$ corresponding to the injected
template at its original amplitude. The uncertainty $\sigma_A$ is therefore
an uncertainty in the dimensionless signal amplitude rather than a
temperature RMS.

For the dedicated foreground-flexibility test, we additionally include
\begin{equation}
  T_{{\rm flex},p}^{(k)}(t,\nu)
  =
  T_{{\rm FG},p}^{\rm GSM}(t,\nu)
  \left[
  \ln\!\left(\frac{\nu}{\nu_{\rm piv}}\right)
  \right]^k,
  \qquad k=1,2,3,
  \label{eq:foreground_modes}
\end{equation}
where $\nu_{\rm piv}$ is the geometric mean of the fitted frequencies. These
terms allow smooth changes in the spectral shape of the foreground template;
they do not represent independent sky models. Unless stated otherwise, their
coefficients are shared across all fitted time samples and both XX and YY
products.

\subsection{Template fitting and parameter estimation}
\label{subsec:gls_solution}

Let $m_i(\boldsymbol\theta)$ denote the model prediction for the $i$th
reduced temperature measurement, where
$\boldsymbol\theta=(A_{21},a_{\rm FG},\ldots)^{\mathsf T}$ contains the
signal amplitude and the fitted foreground coefficients. Under the fiducial
independent-noise model, we determine these parameters by minimising
\begin{equation}
  \chi^2(\boldsymbol\theta)
  =
  \sum_{i=1}^{N_{\rm data}}
  \frac{
  \left[y_i-m_i(\boldsymbol\theta)\right]^2
  }{
  \sigma_{T,i}^2
  },
  \label{eq:weighted_template_fit}
\end{equation}
where \(y_i\) is the measured temperature and \(\sigma_{T,i}\) is its
thermal-noise uncertainty. Measurements with lower thermal noise therefore
receive greater weight in the fit. This is a generalised least-squares
(GLS) fit; for the fiducial diagonal covariance, it reduces to
inverse-variance weighted least squares, while the correlated-noise tests
use the corresponding propagated covariance.

The model is linear in all fitted coefficients. For numerical stability, the
data and templates are first weighted by $1/\sigma_{T,i}$, and each weighted
template is rescaled to unit norm. The fit is then solved using singular-value
decomposition (SVD), after which the coefficients are converted back to their
original normalisation. This rescaling improves numerical stability without
changing the fitted physical parameters.

The same fit provides the parameter covariance
$\boldsymbol\Sigma_{\theta}$. We quote the uncertainty in the recovered
global-signal amplitude as
\begin{equation}
  \sigma_A
  =
  \left[
  \left(\boldsymbol\Sigma_{\theta}\right)_{A_{21}A_{21}}
  \right]^{1/2}.
  \label{eq:signal_amplitude_uncertainty}
\end{equation}
This uncertainty is obtained from the joint signal--foreground
covariance and includes their parameter degeneracy; it is not the smaller
conditional uncertainty obtained by fixing the foreground coefficients.
We also monitor the numerical rank, condition number, and parameter
correlations to identify degeneracies between the signal and foreground
templates. Only full-rank fits are assigned finite parameter uncertainties;
a rank-deficient fit is treated as unidentifiable. Numerical rank is
determined from the column-scaled design matrix using a relative singular-value
threshold of $10^{-12}$.

The SVD implementation was cross-checked against independent linear-algebra
solvers, which gave numerically consistent results.

\subsection{Fit interpretation and validation}
\label{subsec:fit_diagnostics}

The reduced-domain noise equivalence follows from linear propagation.
Stacking the real and imaginary visibility components into a real vector
$\boldsymbol v$, write the fixed compression as
$\boldsymbol T=\boldsymbol R\boldsymbol v$. For jointly Gaussian noise,
\begin{equation}
  \boldsymbol C_T=\boldsymbol R\boldsymbol C_v\boldsymbol R^{\mathsf T}.
  \label{eq:general_noise_propagation}
\end{equation}
This identity also holds for correlated baselines, provided their full
covariance is propagated. Sampling independent reduced cells is justified
only when the resulting $\boldsymbol C_T$ is diagonal; correlations between
times, frequencies, or co-polarisations would require the corresponding
off-diagonal terms.

When the fitted signal template differs from the true signal shape,
$\widehat A_{21}$ should be interpreted as the amplitude that gives the best
match after accounting for the fitted foreground components. It is not
necessarily the physical depth of the absorption trough. Consequently,
$\widehat A_{21}$ may differ from the injected amplitude even when the signal
transfer is implemented correctly, because the fitted and true signal shapes
may overlap only partially.

We validated the temperature estimator and its predicted variance using 1000
independent baseline-level complex-noise realisations over a representative
set of 528 data cells. The normalised real and imaginary projections were
consistent with standard Gaussian distributions, with no significant
correlations between different cells. This supports drawing the fiducial
thermal noise directly in the reduced-temperature domain as
\begin{equation}
  \delta T_i
  \sim
  \mathcal{N}(0,\sigma_{T,i}^2).
  \label{eq:reduced_noise_sampling}
\end{equation}

This baseline-level check validates the propagation for the sampled
independent-noise cells. The larger reduced-domain Monte Carlo ensembles
instead test the fitter's uncertainty calibration conditional on the
adopted covariance; drawing and fitting with that same covariance does not
validate a physical receiver-noise model. The controlled baseline-correlated
case is addressed separately in Section~\ref{subsec:noise_crosstalk}.

For each fit, we report the residual RMS and the reduced chi-square. Under the
fiducial independent-noise model, the latter is
\begin{equation}
  \chi^2_{\rm red}
  =
  \frac{1}{N_{\rm data}-N_{\rm par}}
  \sum_{i=1}^{N_{\rm data}}
  \frac{
  \left[y_i-m_i(\widehat{\boldsymbol\theta})\right]^2
  }{
  \sigma_{T,i}^2
  },
  \label{eq:reduced_chi_square}
\end{equation}
where $N_{\rm par}$ is the number of fitted parameters. The correlated-noise
tests use the corresponding form based on the propagated noise covariance.

For simulations with a known injected amplitude $A_{\rm inj}$, we also
calculate the normalised recovery error
\begin{equation}
  z_A
  =
  \frac{
  \widehat A_{21}-A_{\rm inj}
  }{
  \sigma_A
  }.
  \label{eq:amplitude_pull}
\end{equation}
For a well-calibrated and unbiased fit, the ensemble distribution of $z_A$
should have a mean close to zero and a standard deviation close to unity. We
also compare the empirical 68 and 95 per cent coverage with the corresponding
Gaussian expectations. Together with the residual RMS, reduced chi-square,
and the signal-null imaginary projection, these tests help distinguish noise
or normalisation problems from biases caused by foreground, signal-template,
or instrument-response mismatch.

\section{Results}
\label{sec:results}

\subsection{Matched-model validation}
\label{sec:matched_validation}

We first validate the internal consistency of the reduction and extraction
pipeline under exactly matched assumptions. For this test, the foreground
template, global-signal template, monopole-response kernel, and thermal-noise
covariance used in the fit are identical to those used to construct the
simulated data. The four spectra introduced in
Section~\ref{subsec:eor_model} are used only as benchmark signals for this
validation.

The analysis uses the full $50$--$100~\mathrm{MHz}$ band, $\rho_{\max}=1$, and the
XX and YY cross-correlations. The foreground is represented by the complete
reduced GSM2016 template with one fitted normalisation amplitude. In noiseless
signal-only and foreground-plus-signal tests, all four benchmark spectra are
recovered with $A_{21}=1$ to an absolute accuracy better than $10^{-8}$.
Foreground-only tests return $A_{21}=0$ to the same precision. The
visibility-to-temperature compression and GLS normalisation therefore
preserve the injected monopole signal in the matched limit.

\begin{figure*}[t]
  \centering
  \includegraphics[width=0.7\textwidth]{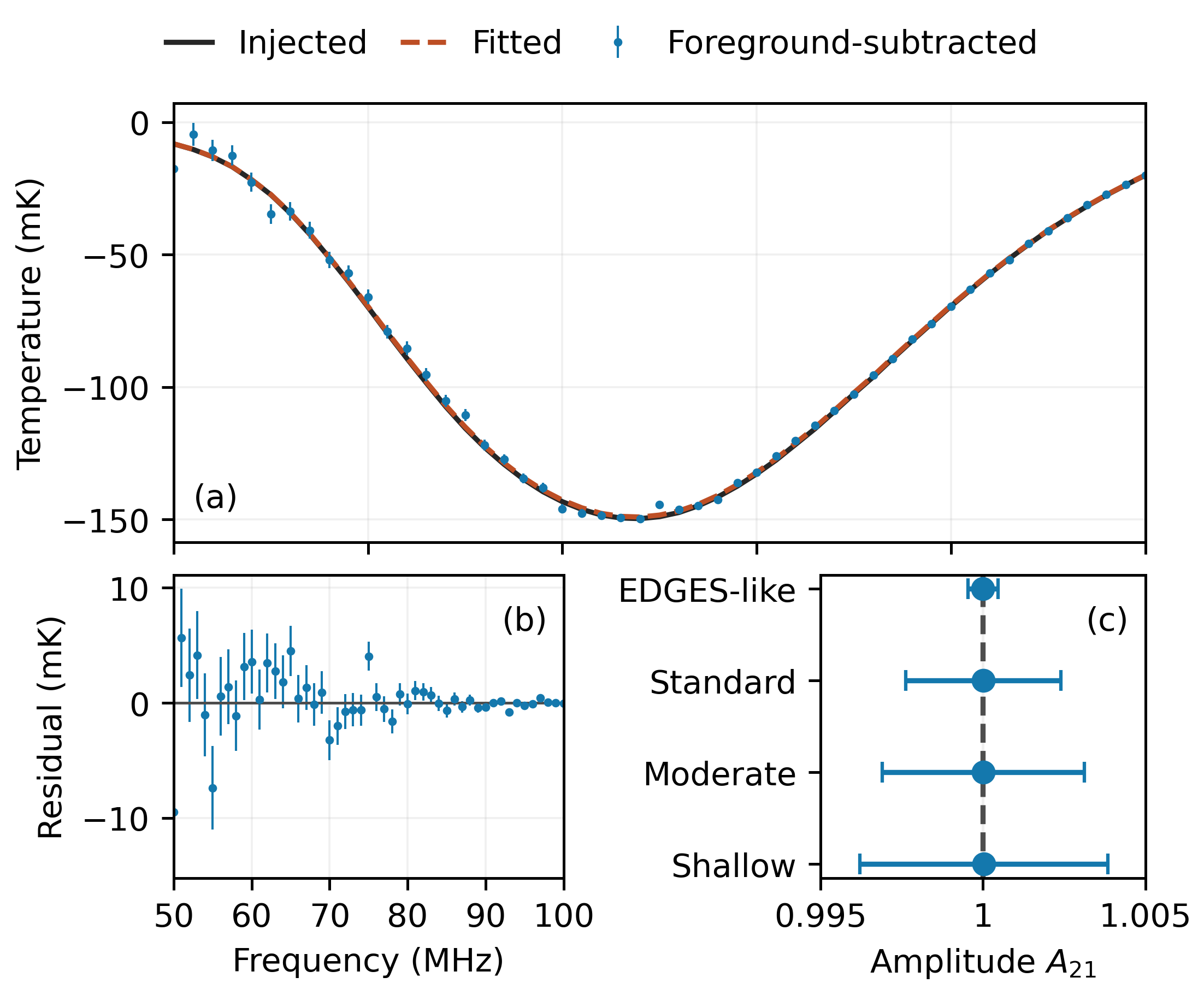}
  \caption{Matched-model pipeline validation. (a) Representative recovery of
  the standard-inspired \textsc{globalemu} benchmark after subtraction of the
  fitted foreground. The fit is performed on the full unaveraged data vector.
  (b) Frequency-binned residuals for the same realisation. (c) Mean recovered
  amplitude and empirical standard deviation from $10\,000$ independent
  thermal-noise realisations for each benchmark signal. The vertical dashed
  line marks the injected value, $A_{21}=1$.
  The error bars in (a) and (b) show only the propagated thermal-noise
  scale of each frequency average, not uncertainty bands for the fitted
  spectrum. In contrast, panel (c) shows the scatter from joint fits with
  a free foreground amplitude and therefore includes signal--foreground
  degeneracy.}
  \label{fig:matched_validation_suite}
\end{figure*}

Figure~\ref{fig:matched_validation_suite}(a) shows a representative thermal
noise realisation for the standard-inspired \textsc{globalemu} spectrum. The
foreground-subtracted points are inverse-variance averages over time and
co-polarisation at each frequency and are displayed only for clarity; the fit
uses all $360\times51\times2=36\,720$ reduced data samples. The recovered
amplitude is
\begin{equation}
  \widehat A_{21}=0.9959\pm0.0024,
  \qquad \chi^2_{\rm red}=0.9875.
\end{equation}
The frequency-binned residuals shown in panel (b) are consistent with the
propagated thermal uncertainties.

The recovered spectra and residuals for the other three benchmarks,
using the same representative seed, are shown in
Figure~\ref{fig:matched_all_benchmarks} in
Appendix~\ref{app:revision_diagnostics}.

To test the statistical calibration, we generate $10\,000$ independent
thermal-noise realisations for each benchmark. In all four cases, the ensemble
mean of $\widehat A_{21}$ lies within $0.009\,\sigma_A$ of the injected value,
and the empirical scatter agrees with the formal GLS uncertainty to within
$1.1$ per cent. The pull standard deviations are $0.998$--$1.011$, while the
empirical 68 and 95 per cent coverages are $67.1$--$68.1$ per cent and
$94.7$--$95.1$ per cent, respectively. The ensemble-mean reduced chi-square
is $1.000$. Matched foreground-plus-noise simulations with no injected
global signal also recover amplitudes consistent with zero.

Panel (c) reports the scatter of the recovered dimensionless amplitude, not a
temperature RMS\@. Both template depth and its degeneracy with the
foreground affect this fractional uncertainty. Table~\ref{tab:matched_joint_parameters}
reports the joint best-fitting amplitudes and covariance for all four
benchmarks. Their signal--foreground correlation coefficients are $0.545$,
$0.868$, $0.874$, and $0.096$ for the EDGES-like, standard, moderate, and
shallow spectra, respectively. The smaller EDGES-like amplitude uncertainty
does not imply the weakest degeneracy: the shallow benchmark has the
smallest correlation but a much smaller native signal depth. The very small
foreground-amplitude uncertainties are conditional on the exact foreground
shape and instrument model; they do not measure the accuracy of GSM2016.
The scaled design-matrix condition numbers of $1.10$--$3.85$ indicate a
well-conditioned fit.

\input{revision2_joint_fit_table}

These tests demonstrate that the matched pipeline is unbiased and that its
thermal uncertainty is correctly propagated. They establish a controlled
reference case only; the signal populations and perturbations used in the
subsequent mismatch tests are specified independently.

% Source: section_5_2_analysis_choices.tex
\subsection{Analysis choices}
\label{subsec:analysis_choices}

We examine the effects of foreground flexibility and baseline selection
in matched simulations. The reference foreground $F_0(t,\nu,p)$,
defined in Equation~\eqref{eq:foreground_response_definition}, is obtained
by applying the same visibility-to-temperature reduction to the
frequency-dependent GSM2016 simulations.

We vary the foreground flexibility using
\begin{equation}
  F^{(q)}(t,\nu,p)
  =F_0(t,\nu,p)
  \sum_{k=0}^{q}a_k
  \left[\ln\!\left(\frac{\nu}{\nu_{\rm piv}}\right)\right]^k,
  \quad q=0,1,2,3,
\end{equation}
with coefficients shared across times and co-polarisations.
The amplitude-only model corresponds to $q=0$.

Since the simulated foreground is exactly $F_0$, all four orders
recover $A_{21}=1$, $a_0=1$, and $a_{k>0}=0$ to within $10^{-8}$ in the
noiseless tests for each benchmark. A particular noisy realisation can,
however, give different best-fitting parameters as the order changes.
Refitting the same standard-benchmark realisation shown in
Figure~\ref{fig:matched_validation_suite} gives
$\widehat A_{21}=(0.9959,0.9962,0.9986,0.9958)$ for $q=0,1,2,3$.
The corresponding foreground offsets are
$10^7(\widehat a_0-1)=(-0.8001,0.09450,2.020,1.214)$; all foreground
coefficients in these four fits lie within $2.1$ formal standard deviations
of their injected values. These shifts reflect the redistribution of one
noise realisation among the fitted components, not a correction required
by the matched foreground.

The orders $q=0,1,2,3$ are specified in advance as a controlled
comparison, rather than selected from the residuals. As shown in
Table~\ref{tab:analysis_choices}, linear, quadratic, and cubic terms increase
$\sigma_A$ by $0.3$, $58.4$, and $69.7$ per cent, respectively. We retain
the amplitude-only model as the matched reference; the benefit of additional
freedom under foreground mismatch is tested in
Section~\ref{subsec:foreground_mismatch}.

We do not prescribe increasing foreground order in response to
residual structure in real data. Such structure could arise from the unknown
21-cm signal, foreground error, or instrumental effects; improved
goodness of fit alone cannot distinguish these contributions. Real-data
model selection would require joint, instrument-aware forward modelling and
validation across plausible signal and foreground families. The tests here
quantify a controlled bias--variance trade-off, not a procedure for selecting
the correct model from unknown data.

The signal-template-bank tests retain a matched foreground response,
whereas the foreground-mismatch tests use the correct injected signal shape.
These separate tests do not establish unbiased recovery when both
assumptions are relaxed simultaneously.

\begin{table*}[t]
  \centering
  \caption{Dependence of the matched signal-amplitude uncertainty on
  foreground flexibility and hard baseline selection. Percentage changes are
  measured relative to the reference setting within each block. Foreground
  results use 500 thermal-noise realisations for the first two foreground
  models and 20 for the higher-order diagnostic models; baseline results use
  200. The noiseless matched fits are unbiased throughout.
  The reported $\sigma_A$ values are calculated from the full joint
  signal--foreground parameter covariance for each fixed model. The Monte
  Carlo realisations check the sampling behaviour and do not determine these
  formal uncertainties.}
  \label{tab:analysis_choices}
  \begin{tabular}{lccc}
    \hline
    Configuration & Median selected baselines & $\sigma_A$ &
    Change in $\sigma_A$ \\
    \hline
    \multicolumn{4}{l}{\textit{Foreground flexibility at $\rho_{\max}=1$}}\\
    Template amplitude             & $1\,181$ & 0.002388 & Reference \\
    Linear logarithmic terms  & $1\,181$ & 0.002395 & $+0.3\%$ \\
    Quadratic logarithmic terms & $1\,181$ & 0.003783 & $+58.4\%$ \\
    Cubic logarithmic terms   & $1\,181$ & 0.004052 & $+69.7\%$ \\
    \hline
    \multicolumn{4}{l}{\textit{Hard baseline cut with the template-amplitude foreground model}}\\
    $\rho_{\max}=0.6$ & 414  & 0.003655 & $+53.1\%$ \\
    $\rho_{\max}=0.7$ & 548  & 0.002797 & $+17.1\%$ \\
    $\rho_{\max}=0.8$ & 699  & 0.002503 & $+4.8\%$ \\
    $\rho_{\max}=1.0$ & $1\,181$ & 0.002388 & Reference \\
    $\rho_{\max}=1.2$ & $1\,697$ & 0.002245 & $-6.0\%$ \\
    \hline
  \end{tabular}
\end{table*}

For the baseline test, the foreground and signal templates are regenerated
with the same hard cut as the data at each value of $\rho_{\max}$. The lower
part of Table~\ref{tab:analysis_choices} shows that the matched recovery
remains unbiased throughout the tested range. Increasing $\rho_{\max}$ adds
baselines and gradually improves the thermal-noise precision. Extending the
cut from $\rho_{\max}=1.0$ to $1.2$ increases the median number of selected
baselines by approximately $44$ per cent, but reduces $\sigma_A$ by only
$6.0$ per cent. The main matched-recovery conclusion therefore does not
depend sensitively on selecting exactly $\rho_{\max}=1$.

For the subsequent controlled mismatch experiments, we retain
$\rho_{\max}=1$ as a convenient reference corresponding to baselines shorter
than one wavelength. This value is neither mandatory nor claimed to be a
unique optimum; $\rho_{\max}=1.2$ provides slightly better thermal-noise
sensitivity in the matched limit. Unless stated otherwise, the following
tests use this baseline cut and the template-amplitude foreground model so
that one source of mismatch can be varied at a time.

% Source: section_5_3_signal_mismatch.tex
\subsection{Signal-model mismatch}
\label{subsec:signal_mismatch}

The matched tests in Section~\ref{sec:matched_validation} assume that the
spectral shape of the global signal is known and fit only its amplitude. We
now relax this assumption in two stages. First, we quantify the failure of a
single fixed template when the injected centre and width differ from those
used in the fit. We then replace the single template with a finite template
bank and test the recovery of signals that are not members of that bank.

For the controlled mismatch test, the analysis template is a flattened
Gaussian with centre $\nu_0=78.3~\mathrm{MHz}$, width
$w=20.7~\mathrm{MHz}$, flattening parameter $\tau=7$, and depth
$150~\mathrm{mK}$. The injected centre is shifted from this value by
$-10$ to $+10~\mathrm{MHz}$, and the injected width is varied between $0.6$
and $1.5$ times the reference width. Additional tests vary $\tau$ and the
signal depth. In every case the foreground and instrumental response remain
matched, so that the observed differences arise from the signal model alone.

\begin{figure*}[t]
  \centering
  \includegraphics[width=0.8\textwidth]{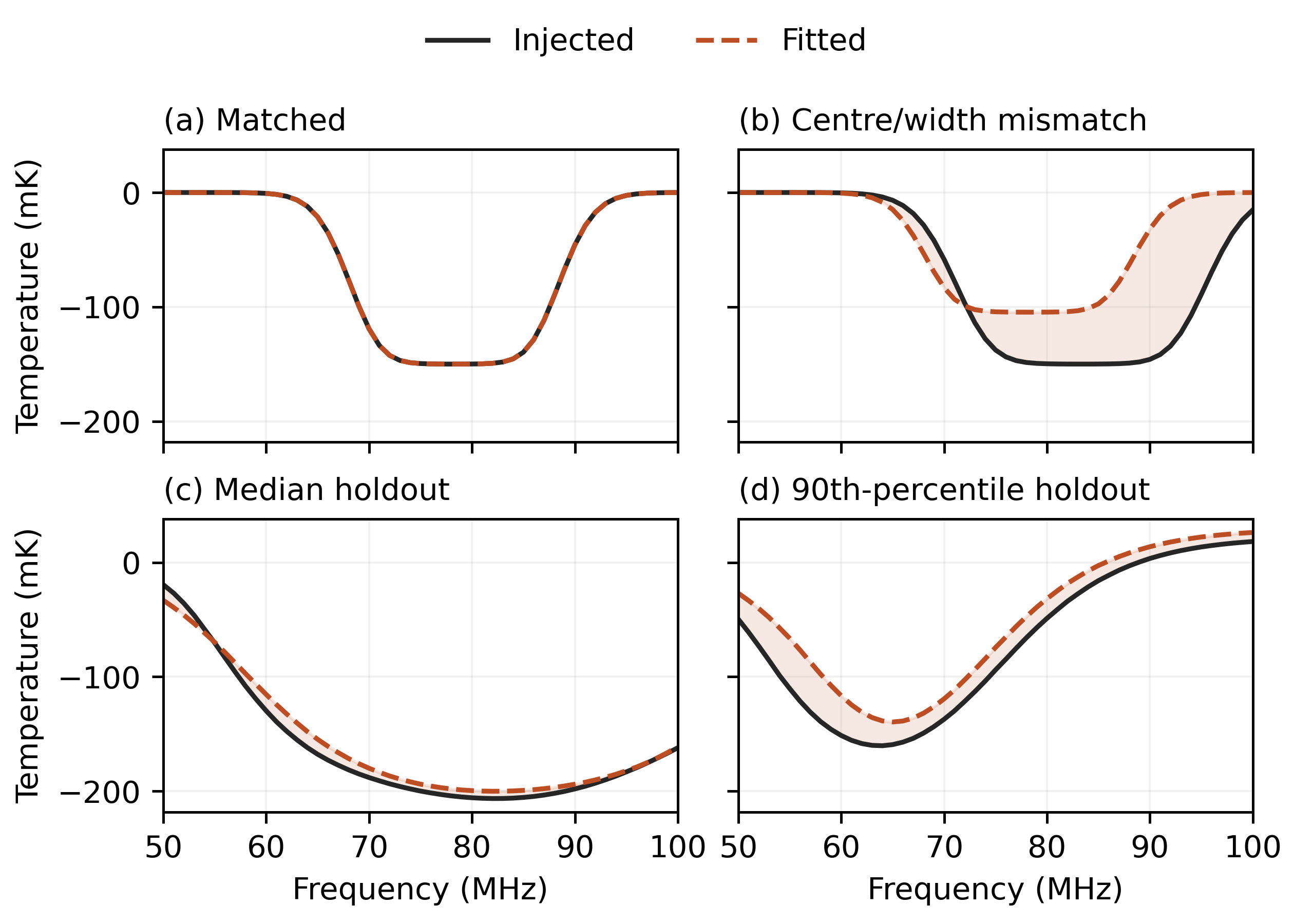}
  \caption{Signal-shape mismatch and template-bank recovery. Black solid
  curves show the injected signals and orange dashed curves show the fitted
  signals; the shaded region marks their difference. (a) A flattened-Gaussian
  signal fitted with its matching template. (b) The same fixed template fitted
  to a signal whose centre is shifted by $+5~\mathrm{MHz}$ and whose width is
  20 per cent larger. The curves in panels (a) and (b) use the ensemble-mean
  fitted amplitude from 200 thermal-noise realisations. (c) A withheld
  \textsc{globalemu} holdout with waveform error closest to the median of the
  holdout population. (d) A holdout with error closest to the 90th percentile.
  Panels (c) and (d) show deterministic, noise-free fits in order to isolate
  finite-bank signal-model error.}
  \label{fig:signal_model_mismatch}
\end{figure*}

Once the signal shapes differ, the fitted amplitude is no longer an estimate
of the physical absorption depth. Instead, it is the noise-weighted
projection of the true signal onto the assumed template after foreground
marginalisation. Figure~\ref{fig:signal_model_mismatch}(a) illustrates the
matched case, for which the two curves agree to a waveform RMS of
$0.005~\mathrm{mK}$. The noiseless matched closure is below
$10^{-8}~\mathrm{mK}$; the small offset shown here is consistent with the
finite mean of 200 thermal-noise realisations. Their mean recovered amplitude
is $0.999942$, with a standard error of $0.000112$. In panel (b), the
injected centre is shifted by
$+5~\mathrm{MHz}$ and the width is increased by 20 per cent. The fixed
template then returns a projected depth of approximately $105~\mathrm{mK}$
for a $150~\mathrm{mK}$ injected absorption and has a waveform RMS error of
$51.6~\mathrm{mK}$. The full centre--width sweep shows the same behaviour:
the matched point is unbiased, while departures in either parameter produce
increasing waveform error and poorer likelihood relative to the correct
template. Fitting only the amplitude of a fixed signal template is therefore suitable
for pipeline validation, but not for inference when the signal shape is
unknown.

To allow the signal shape to vary, we analytically profile the foreground and
signal amplitudes over a bank of 1430 flattened-Gaussian templates spanning
centre frequency, width, and flattening parameter. The best-fitting template
is selected by its profiled likelihood. This is a direct template search
rather than a trained reconstruction model. Tests using 51 signals placed
between the grid points recover the centre to $0.50~\mathrm{MHz}$ and the
width to $1~\mathrm{MHz}$ in the deterministic limit. Their median absolute
depth error is $2.11~\mathrm{mK}$ and their median waveform RMS error is
$7.47~\mathrm{mK}$, with 90th-percentile values of $4.06$ and
$10.29~\mathrm{mK}$, respectively. The exact bank and off-grid test sets are
given in Appendix~\ref{app:signal_banks}.

We further test spectral shapes generated directly with
\textsc{globalemu}. One hundred spectra are used as the template bank and a
disjoint set of 200 spectra is retained as holdout data. Each bank spectrum
is normalised by its trough depth, while its physical depth is fitted
analytically together with the foreground amplitude. The recovered trough
properties and waveform errors for the deterministic holdouts are summarised
in Table~\ref{tab:signal_holdout_recovery}. Representative median- and
90th-percentile cases are shown in
Figure~\ref{fig:signal_model_mismatch}(c) and (d). Across the full population,
the median absolute trough-frequency error is $1.50~\mathrm{MHz}$ and the
median absolute depth error is $5.30~\mathrm{mK}$. The corresponding
90th-percentile errors are $3.50~\mathrm{MHz}$ and $18.27~\mathrm{mK}$.
The population sampling, selection cuts, partition, and random seed are
specified in Appendix~\ref{app:signal_banks}.

\begin{table}[t]
  \centering
  \caption{Recovery of signals not included in the corresponding template
  bank. Values are the median, with the 90th percentile in parentheses, for
  deterministic holdout fits.}
  \label{tab:signal_holdout_recovery}
  \begin{tabular}{lccc}
    \hline
    Holdout set & $|\Delta\nu_{\rm trough}|$ &
    $|\Delta T_{\rm trough}|$ & Waveform RMS \\
     & (MHz) & (mK) & (mK) \\
    \hline
    Flattened Gaussian & $0.50\ (0.50)$ & $2.11\ (4.06)$ & $7.47\ (10.29)$ \\
    \textsc{globalemu} & $1.50\ (3.50)$ & $5.30\ (18.27)$ & $8.15\ (22.83)$ \\
    \hline
  \end{tabular}
\end{table}

Searching multiple templates introduces a look-elsewhere effect. We calibrate
the maximum one-sided template signal-to-noise ratio using $10\,000$
foreground-plus-noise realisations with no injected global signal. The
95 per cent global threshold is a maximum local signal-to-noise ratio of
2.74 for the 1430-member flattened-Gaussian bank and 2.57 for the
100-member \textsc{globalemu} bank. All 200 \textsc{globalemu} holdouts exceed
the latter threshold; the weakest
has a local signal-to-noise ratio of 53.4 in the present ideal thermal-noise
model. Their recovery error is therefore
dominated by the finite coverage of the template bank rather than by thermal
noise.

These tests show that exact-template amplitude recovery does not extend to an
incorrect signal shape, but that the centre, depth, and overall waveform can
be recovered without fixing a unique template in advance. The
\textsc{globalemu} bank and holdouts are drawn from the same model population,
so this result establishes within-family recovery rather than a model-free
reconstruction of an arbitrary global signal.

% Source: section_5_4_foreground_mismatch.tex
\subsection{Foreground-model mismatch}
\label{subsec:foreground_mismatch}

The preceding tests use the same reduced GSM2016 foreground response in the
simulated data and in the fit. We now perturb the foreground in the data while
retaining the unperturbed template in the analysis. This isolates the effect
of smooth foreground-model error and tests whether the additional degrees of
freedom considered in Section~\ref{subsec:analysis_choices} can reduce the
resulting signal bias.

Let $F_0(t,\nu,p)$ denote the reference reduced foreground and define
$x=\ln(\nu/75~\mathrm{MHz})$. We construct four controlled foreground truths,
\begin{equation}
\begin{split}
  F_{\rm tilt} &= F_0\exp(\delta\beta x),\\
  F_{\rm curvature} &= F_0\exp(c x^2),\\
  F_{\rm time} &= F_0\exp\left[\delta\beta
  \cos\left(\frac{2\pi t}{24~\mathrm{h}}\right)x\right],\\
  F_{\rm pol} &= F_0\exp(s_p\delta\beta x),
  \qquad s_{XX}=-1,\quad s_{YY}=+1.
\end{split}
\end{equation}
The first perturbation represents a global spectral-index offset, the second
introduces log-frequency curvature, the third makes the spectral index vary
over the drift scan, and the fourth assigns opposite spectral-index offsets
to XX and YY\@. For each family, the exponent amplitude is varied over
$10^{-4}$, $3\times10^{-4}$, $10^{-3}$, $3\times10^{-3}$, $10^{-2}$,
$3\times10^{-2}$, and $10^{-1}$. The standard \textsc{globalemu} signal is
injected with unit amplitude, while the beam, noise covariance, and signal
template remain matched.

For the global tilt and curvature tests, the non-matching analysis fits only
the amplitude of $F_0$. The adapted analyses add a global linear or quadratic
log-frequency correction, respectively. For the time-dependent and
polarisation-dependent perturbations, both analyses include a linear
spectral correction, but the non-matching model shares its coefficients over
all times and co-polarisations. The adapted models allow the coefficients to
vary independently with time or co-polarisation, as appropriate. This
comparison tests whether foreground flexibility must match the structure of
the modelling error, rather than merely increasing the total number of fit
parameters.

The adapted terms and their time or polarisation grouping are chosen
in advance to represent the imposed perturbation, not inferred from
residual structure. These tests measure the benefit of knowing the type of
foreground error; they do not demonstrate blind identification of that error
in real data.

Table~\ref{tab:foreground_mismatch} reports the deterministic signal bias at
a common mismatch amplitude of $10^{-4}$. Despite the small fractional
perturbation, the non-matching models produce biases of
$25$--$46\,\sigma_A$. This occurs because a small residual from a foreground
with a kilokelvin-scale temperature can remain much larger than the global
21-cm signal and can project onto its spectral shape. Thermal-noise
realisations fluctuate around the same deterministic offsets and therefore
do not remove the bias.

\begin{table*}[t]
  \centering
  \caption{Sensitivity to controlled foreground-model mismatch. Biases are
  evaluated at an exponent amplitude of $10^{-4}$. The $1\sigma$ tolerance is
  the mismatch amplitude at which the deterministic bias of the adapted model
  reaches its formal signal-amplitude uncertainty. The statistical cost is
  the increase in $\sigma_A$ relative to the template-amplitude reference
  analysis.}
  \label{tab:foreground_mismatch}
  \begin{tabular}{lccccc}
    \hline
    Foreground perturbation & Non-matching bias & Adapted model &
    Adapted bias & $1\sigma$ tolerance & Statistical cost \\
     & at $10^{-4}$ & & at $10^{-4}$ & & \\
    \hline
    Global spectral tilt
      & $25.6\,\sigma_A$ & Linear correction
      & $2.27\times10^{-3}\,\sigma_A$ & $2.10\times10^{-3}$ & $+0.3\%$ \\
    Spectral curvature
      & $46.2\,\sigma_A$ & Quadratic correction
      & $-3.56\times10^{-5}\,\sigma_A$ & $1.68\times10^{-2}$ & $+58.4\%$ \\
    Time-dependent tilt
      & $-26.8\,\sigma_A$ & Time-dependent linear correction
      & $1.20\times10^{-3}\,\sigma_A$ & $2.89\times10^{-3}$ & $+8.1\%$ \\
    XX/YY differential tilt
      & $25.2\,\sigma_A$ & Polarisation-dependent linear correction
      & $2.28\times10^{-3}\,\sigma_A$ & $2.09\times10^{-3}$ & $+0.6\%$ \\
    \hline
  \end{tabular}
\end{table*}

Allowing the appropriate foreground structure suppresses the bias by several
orders of magnitude. The adapted-model $1\sigma$ tolerances are
$\delta\beta=2.10\times10^{-3}$ for a global tilt,
$c=1.68\times10^{-2}$ for global curvature,
$\delta\beta=2.89\times10^{-3}$ for a 24-h spectral-index modulation, and
$\delta\beta=2.09\times10^{-3}$ for an XX/YY differential tilt. These gains
come with the statistical costs shown in the final column of
Table~\ref{tab:foreground_mismatch}. In particular, a quadratic correction is
effective against the imposed curvature but increases $\sigma_A$ by
58.4 per cent. The results therefore demonstrate a direct
bias--variance trade-off: the minimum-variance matched model is highly
sensitive to foreground error, whereas targeted flexibility provides much
greater tolerance at the cost of weaker signal constraints.

Curvature is distinctive within this tested set: it produces the
largest uncorrected bias ($46.2\,\sigma_A$), yet its adapted tolerance
($1.68\times10^{-2}$) is about six times the next largest tolerance, at the
largest statistical cost ($58.4$ per cent). Its matched quadratic term is
therefore particularly valuable, but the gain is not a general guarantee
against spatially varying foreground errors.

These four perturbations are imposed on the reduced foreground cube;
they do not assign different spectra to independent sky regions. Their
tolerances therefore describe the specified spectral, temporal and
co-polarisation modes, rather than empirical requirements on the full
uncertainty of the low-frequency sky.

\begin{figure}[t]
  \centering
  \includegraphics[width=\columnwidth]{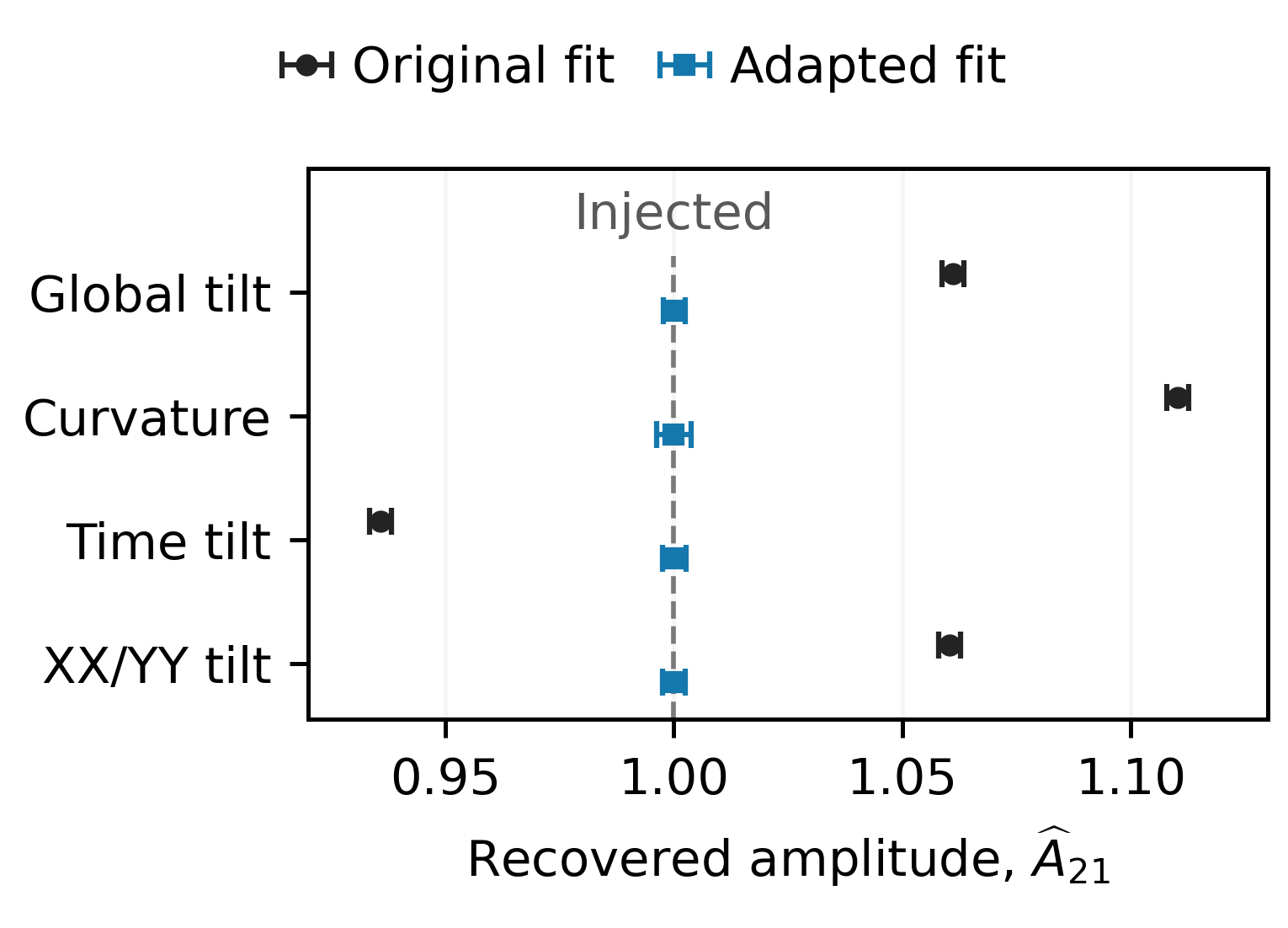}
  \caption{Recovered signal amplitudes at a foreground exponent
  perturbation of $10^{-4}$, using the original and adapted models in
  Table~\ref{tab:foreground_mismatch}. Points show deterministic fits to the
  same perturbed data; bars indicate the formal $1\sigma_A$ thermal
  uncertainties, not a scatter over noise realisations. The dashed line
  marks the injected amplitude, $A_{21}=1$.}
  \label{fig:foreground_adaptation}
\end{figure}

Figure~\ref{fig:foreground_adaptation} compares the recovered amplitudes
for the original and adapted fits at the same exponent amplitude,
$10^{-4}$. The reference line marks the injected value, $A_{21}=1$;
the error bars show each fit's formal uncertainty.

We also introduce spatial variation before the instrumental response.
The GSM2016 sky is divided into three Galactic-latitude regions:
$|b|\leq20^\circ$, $b>20^\circ$, and $b<-20^\circ$. In region $r$, the
perturbed brightness is
\begin{equation}
\begin{split}
 T'_{\rm FG}(\hat{\boldsymbol n},\nu)
 &=T_{\rm GSM2016}(\hat{\boldsymbol n},\nu)\\
 &\quad\times\exp\{\epsilon[b_r x+c_r x^2]\},
\end{split}
\label{eq:regional_foreground_error}
\end{equation}
where $x=\ln(\nu/75~\mathrm{MHz})$, $b_r=(1,-0.5,-1)$ and
$c_r=(-0.5,1,-1)$ in the stated region order.
We test the tilt and curvature terms separately and together, with
$|\epsilon|\in\{10^{-5},3\times10^{-5},10^{-4},3\times10^{-4},
10^{-3},3\times10^{-3},10^{-2}\}$, both signs, and an unperturbed control.

The three regional responses are simulated at $N_{\rm side}=256$ on
the original 51-channel, 360-time-sample grid and combined using the linearity
of the measurement and compression. Their sum is checked against the
unperturbed foreground, and direct perturbed-sky runs at three frequencies
check the combination on a short time subset. The fits retain the nominal
beam, covariance and globally shared foreground terms of orders $q=0$--3;
they are not supplied with the exact regional response templates. All four
benchmark signals are tested with deterministic injection and null fits.
Twenty-seed checks additionally use $\epsilon=10^{-3}$ and $q=0,2$ for
each perturbation family and benchmark.

The regional sum reproduces the nominal foreground within
$5.5\times10^{-12}~\mathrm{K}$; its projection onto the fitted signal is
below $6\times10^{-10}\,\sigma_A$ for every benchmark and order. The
large mismatch biases are therefore not numerical closure errors.
For the standard benchmark at $\epsilon=10^{-4}$, adding a global quadratic term changes the absolute
regional-curvature bias from $20.7$ to $5.0\,\sigma_A$, but increases the
regional-tilt bias from $70.2$ to $100.2\,\sigma_A$ and the combined bias
from $49.6$ to $95.2\,\sigma_A$. Cubic freedom does not remove these biases.
The quantitative behaviour depends on the benchmark, but no tested global
order keeps all three error families and all four signals below
$1\sigma_A$ at this amplitude.

Unlike a spatially coherent deformation, each region contributes a
different time-, frequency- and polarisation-dependent response. Multiplying
the total foreground by one global polynomial cannot generally represent
these changes. Additional terms can reduce the noise-weighted residual while
increasing the component attributed to the signal. The benefit of the
shape-matched corrections in Table~\ref{tab:foreground_mismatch} therefore
does not extend automatically to spatially varying sky errors. This
three-region experiment is a controlled step towards spatial realism, not a
complete assessment of foreground uncertainty.

% Source: section_5_5_beam_mismatch.tex
\subsection{Beam-model mismatch}
\label{subsec:beam_mismatch}

Beam error affects the analysis in two distinct ways. It changes the response
to a spatially uniform signal and therefore the monopole transfer function,
but it also changes the much brighter beam-weighted foreground. We isolate
these effects with direct \textsc{oskar} full-sky reruns in which the beam used
to generate the data differs from the nominal beam retained by the analysis.

For each perturbed beam, the per-frequency GSM2016 maps are integrated over
the full sky using the same station, time sampling, and frequency grid as the
reference simulation. The beam is evaluated continuously at each HEALPix
direction, so the angular size of a sky pixel does not set the smallest
perturbation that can be applied. A separate uniform $1~\mathrm{K}$ simulation measures
the monopole response of that beam. The resulting foreground and signal
visibilities are reduced with the nominal response kernel at
$\rho_{\max}=1$, and the extraction retains the nominal foreground and signal
templates. The nominal numerical-beam closure gives
$\widehat A_{21}=1$ with $\sigma_A=0.002388$, while a separately matched
auxiliary Gaussian reference gives $\widehat A_{21}=1$ with
$\sigma_A=0.01072$; their absolute amplitude closure errors are below
$9\times10^{-12}$.

The beam perturbations are divided into two groups. One modifies the available
numerical SKA-Low element pattern through voltage tapers and random X/Y
orientation offsets. The other uses a separately matched Gaussian beam with
a configured reference full width at half maximum (FWHM) of $90^\circ$
at 75 MHz to test pointing and width errors. The Gaussian tests are
analysis diagnostics and are not models of the SKA-Low embedded-element beam.
For the chromatic tests, we define
$x=(\nu-75~\mathrm{MHz})/(25~\mathrm{MHz})$: the pointing and width
perturbations scale as $x$, while the voltage-taper exponent scales as $x^2$.
The values reported below are evaluated at the upper band edge,
$100~\mathrm{MHz}$, and all 51 channels are included in the fit.
Gaussian width tolerances are quoted as changes in the configured
75-MHz reference-width parameter; they are not direct measurements of the
beam's angular width at 100 MHz. Full
perturbation definitions, sampled grids, and random seeds are given in
Appendix~\ref{app:beam_perturbations}.

Table~\ref{tab:beam_mismatch} lists the perturbation at which the deterministic
amplitude bias reaches $1\sigma_A$. Each reported threshold is obtained by
log--log interpolation between bracketing simulated perturbations; values
requiring extrapolation are retained in the machine-readable results but are
not reported here. Values are rounded to three significant figures to
avoid implying greater numerical precision. The extremely small values
reflect the large ratio between the foreground and global-signal temperatures
in this ideal high-sensitivity experiment. They should be interpreted as
tolerances within the specified controlled model, rather than as engineering
requirements for SKA-Low.
In the locally linear regime, the reciprocal of a listed tolerance gives the
corresponding bias slope in units of $\sigma_A$ per stated perturbation unit.

\begin{table*}[t]
  \centering
  \caption{Controlled $1\sigma$ beam-mismatch tolerances from direct
  \textsc{oskar} full-sky reruns. Numerical-pattern perturbations modify the
  available SKA element pattern. Auxiliary Gaussian values are sensitivity
  diagnostics for a separately matched $90^\circ$-FWHM beam and are not SKA
  embedded-element specifications. ppm denotes parts per million.
  These values use the standard \textsc{globalemu} benchmark at unit
  amplitude; the four-benchmark comparison is given in
  Appendix~\ref{app:revision_diagnostics}. Width changes are expressed in
  the configured 75-MHz reference-width parameter; chromatic coefficients
  are evaluated at 100 MHz before the intrinsic frequency scaling.}
  \label{tab:beam_mismatch}
  \begin{tabular}{lllc}
    \hline
    Beam family & Perturbation & Foreground analysis & $1\sigma$ equivalent \\
    \hline
    \multicolumn{4}{l}{\textit{Numerical SKA-pattern perturbations}}\\
    Numerical pattern & Static voltage taper
      & Template amplitude & $0.791$ ppm voltage loss at horizon \\
    Numerical pattern & Chromatic voltage taper
      & Template amplitude & $0.206$ ppm voltage loss at horizon at $100~\mathrm{MHz}$ \\
    Numerical pattern & Random X/Y orientation
      & Template amplitude & $2.05~\mathrm{arcsec}$ configured RMS \\
    \hline
    \multicolumn{4}{l}{\textit{Auxiliary Gaussian diagnostics}}\\
    Gaussian & Static pointing offset
      & Template amplitude & $1.22~\mathrm{arcsec}$ \\
    Gaussian & Chromatic pointing offset
      & Template amplitude & $21.3~\mathrm{arcsec}$ at $100~\mathrm{MHz}$ \\
    Gaussian & Static common-width error
      & Template amplitude & $13.7~\mathrm{arcsec}$ reference-width change \\
    Gaussian & Chromatic common-width error
      & Template amplitude & $0.671~\mathrm{arcsec}$ reference-width equivalent \\
    Gaussian & Opposite XX/YY width error
      & Template amplitude & $2.52~\mathrm{arcsec}$ reference-width change \\
    Gaussian & Opposite XX/YY width error
      & Separate time/polarisation amplitudes & $21.4~\mathrm{arcsec}$ reference-width change \\
    \hline
  \end{tabular}
\end{table*}

To determine the origin of the bias, we repeat each analysis in two restricted
branches. In the foreground-mismatch branch, the perturbed beam is used for
the foreground while the signal transfer is kept nominal. In the
signal-transfer branch, the perturbed foreground response is modelled
correctly and only the monopole transfer differs from the analysis template.
Across the extended numerical and auxiliary beam grid, the largest
signal-transfer-only bias with one foreground amplitude is
$0.0124\,\sigma_A$ for the standard benchmark and $0.0650\,\sigma_A$ across
all four benchmarks. By contrast, the full-beam and foreground-only branches
reach order-unity or larger biases over the same grid, and their thresholds
are nearly identical. The dominant failure mode is therefore an incorrect
beam-weighted foreground template, rather than a significant error in the
transfer of the uniform signal. This separation also provides an independent
check that the large biases are not produced by the visibility-to-temperature
normalisation.

Additional foreground freedom is not uniformly beneficial, because its
effect depends on the spectral, temporal, and co-polarisation structure of the
beam error. It is effective when that structure is represented by the added
nuisance modes. For example, allowing separate foreground amplitudes for
each time sample and co-polarisation product increases the auxiliary Gaussian
XX/YY differential-width tolerance in reference-width units from $2.52$ to $21.4~\mathrm{arcsec}$.
This model uses 720 foreground amplitudes and increases the corresponding
$\sigma_A$ from 0.01072 to 0.01818 (69.6 per cent); it is used only as a
diagnostic and does not remove arbitrary beam error.

The direct beam calculations and their angular-resolution convergence check
are described in Appendix~\ref{app:beam_perturbations}.

In signal-only tests, the beam perturbations have a negligible effect on the
recovery of the spatially uniform signal. The bias in the full analysis arises
instead because the same perturbations alter the foreground response, leaving
residual foreground structure that is partially attributed to the global
signal.

% Source: section_5_6_estimator_comparison.tex
\subsection{Comparison with alternative estimators}
\label{subsec:estimator_comparison}

We compare the monopole-projected GLS estimator used in the preceding
sections with alternatives motivated by existing interferometric global-signal
analyses. The comparison is divided into two parts. We first hold the
foreground model fixed and compare only the information retained by different
data reductions. We then hold the reduced data fixed and compare the exact
foreground template with blind smooth foreground models. These tests address
different questions and should not be interpreted as a single ranking of
estimators.

For the compression comparison, every estimator is supplied with the exact
foreground response in its native data representation. The visibility-domain
GLS estimator (VD-GLS) fits the complex cross-correlations directly by
accumulating their noise-weighted sufficient statistics. It is a specialised
two-template implementation of the general linear-estimator approach to an
interferometric monopole measurement \citep{presley2015measuring}. The reference
monopole-projected estimator (MP-GLS) first forms
$\widehat T(t,\nu,p)$ using Equation~\eqref{eq:temperature_estimator}. For
comparison with the \textsc{assassin} analysis of \citet{mckinley2020all}, we
also fit the real visibility against the real monopole response with a
zero-intercept ordinary least-squares (OLS) regression. We use this reduction both
with the time and co-polarisation axes retained (OLS-TF-GLS) and after an
inverse-variance collapse to one value per frequency (ASSASSIN-SPEC).

Table~\ref{tab:estimator_comparison} gives the results from 1000 paired
thermal-noise realisations. The same noise seeds are used for all estimators.
All four deterministic fits recover $A_{21}=1$ with absolute errors below
$5\times10^{-11}$, and their empirical scatter, pull width, coverage, and
reduced chi-square are consistent with the propagated Gaussian noise model.

\begin{table*}[t]
  \centering
  \caption{Comparison of visibility and reduced-temperature estimators in the
  matched foreground limit. $N_{\rm data}$ is the number of real values in
  the fitted representation, and $I/I_{\rm VD}$ is the Fisher information on
  $A_{21}$ relative to direct visibility-domain GLS\@. The Monte Carlo columns
  contain 1000 paired thermal-noise realisations.}
  \label{tab:estimator_comparison}
  \begin{tabular}{llrrrrr}
    \hline
    Estimator & Fitted representation & $N_{\rm data}$ & $\sigma_A$ &
    $\operatorname{std}(\widehat A_{21})$ & $I/I_{\rm VD}$ &
    68 per cent coverage \\
    \hline
    VD-GLS & Complex cross-correlations & $95\,578\,560$ &
      0.001720 & 0.001692 & 1.000 & 67.7 per cent \\
    MP-GLS & $\widehat T(t,\nu,p)$, complex projection & $36\,720$ &
      0.002388 & 0.002326 & 0.519 & 69.5 per cent \\
    OLS-TF-GLS & $\widehat T(t,\nu,p)$, real OLS & $36\,720$ &
      0.002389 & 0.002326 & 0.519 & 69.7 per cent \\
    ASSASSIN-SPEC & One real-OLS spectrum & $51$ &
      0.002761 & 0.002792 & 0.388 & 68.2 per cent \\
    \hline
  \end{tabular}
\end{table*}

We therefore use VD-GLS as the information-optimal benchmark for the
matched two-template problem, while retaining MP-GLS as the reference
reduced representation for the subsequent controlled mismatch tests.

Direct visibility fitting provides the strongest constraint, but the current
MP-GLS reduction replaces approximately $9.6\times10^7$ real visibility
values with 36,720 monopole-equivalent temperatures. Its uncertainty is a
factor of 1.39 larger than the direct-visibility limit, corresponding to
51.9 per cent of the VD-GLS Fisher information for the two-template matched
model. MP-GLS and OLS-TF-GLS are nearly indistinguishable: their reported
uncertainties differ by less than 0.1 per cent. This agreement occurs because
the
selected short-baseline monopole response is almost real; the median fraction
of kernel information contained in its real component is 0.99986.
This value is specific to the adopted layout, element response,
50--100 MHz band, and $\rho_{\max}=1$ selection; it need not hold for
other arrays or baseline ranges. Collapsing
the time and co-polarisation structure to a single spectrum increases
$\sigma_A$ by 15.6 per cent relative to MP-GLS\@. We therefore retain
MP-GLS as the reference estimator: it is not information-lossless, but it is
substantially more compact than VD-GLS and retains information that is lost by
the one-dimensional spectral reduction. Accordingly, VD-GLS is the
information-optimal matched reference, whereas MP-GLS is the compact,
reusable representation used for the modular mismatch sweeps.

We next compare foreground treatments on the same 51-channel ASSASSIN-SPEC
data. In addition to the exact foreground-template amplitude, we fit the
power-law series used by \citet{mckinley2020all},
\begin{equation}
  F_N(\nu)=\sum_{n=0}^{N-1}a_n
  \left(\frac{\nu}{75~\mathrm{MHz}}\right)^{n-2.5},
\end{equation}
with $N=5$, 6, and 7. All three unconstrained orders are retained
as controls, not selected by a model-selection criterion. Separately, we
compare maximally smooth function (MSF) models with $N=5$, 6, and 7, constraining
derivatives of order $m\geq2$ not to change sign across the fitted band
\citep{bevins2021maxsmooth}. The Bayesian information criterion (BIC),
evaluated on the foreground-only full-response development spectrum with
the adopted thermal weights, selects the seven-term model. That term count
and its derivative-sign pattern are then held fixed for the subsequent
joint signal--foreground fits labelled MSF-P7. This selection applies only
to the maximally smooth candidates, not to the ordinary P5--P7 controls or
the independent $q=0$--3 comparison in Section~\ref{subsec:analysis_choices}.
The resulting comparison is summarised in
Table~\ref{tab:foreground_estimator_comparison}.

\begin{table*}[t]
  \centering
  \caption{Foreground-treatment comparison on identical one-dimensional
  ASSASSIN-SPEC data. The ideal case contains a foreground exactly described
  by the power-law series; every method recovers $A_{21}=1$ in that case.
  The full-response columns use the reduced GSM2016 foreground including the
  chromatic interferometric response. The exact-template fit is an oracle
  benchmark rather than a blind foreground analysis.}
  \label{tab:foreground_estimator_comparison}
  \begin{tabular}{lrrr}
    \hline
    Foreground treatment & Ideal $\sigma_A$ &
    Full-response $\widehat A_{21}$ &
    Full-response $\langle\chi^2_{\rm red}\rangle$ \\
    \hline
    Exact response template & 0.002777 & 1.000 & 0.9987 \\
    Power-law series P5     & 0.09529 & 710.5 & $2.652\times10^6$ \\
    Power-law series P6     & 0.09564 & 787.2 & $6.970\times10^5$ \\
    Power-law series P7     & 0.7360 & 2122 & $6.354\times10^5$ \\
    Maximally smooth P7     & 0.7360 & 928.4 & $6.989\times10^5$ \\
    \hline
  \end{tabular}
\end{table*}

In the ideal power-law case, every foreground treatment recovers the injected
amplitude and gives $\langle\chi^2_{\rm red}\rangle\simeq1$. The much larger
$\sigma_A$ values of P5--P7 quantify the statistical cost of replacing the
response-aware template with blind spectral freedom. The MSF constraints are
inactive in this ideal case, so P7 and MSF-P7 coincide.

To connect the ideal and full-response limits, we add controlled fractions of
the residual between the full GSM response and its best P7 representation.
Departure RMS values of $0.127$, $1.27$, and $12.7~\mathrm{mK}$ produce P5
amplitude biases of $0.000710$, $0.00709$, and $0.0710$, corresponding to
$0.00745$, $0.0744$, and $0.745$ times its reported uncertainty. For the
complete GSM2016 foreground plus
chromatic interferometric response, however, none of the tested P5--P7 or
MSF-P7 models provides an adequate representation. Their extreme recovered
amplitudes are accompanied by
$\langle\chi^2_{\rm red}\rangle\sim10^6$, so the result is an explicit
model failure rather than a statistically acceptable false detection.

This failure does not imply that these published foreground models are
invalid in the observing configurations for which they were developed. It
shows that a low-order one-dimensional smooth function cannot absorb the
combined spectral structure of the GSM sky and the chromatic short-baseline
response in the present simulation. Conversely, the exact-template result is
an efficiency benchmark and should not be interpreted as foreground-robust
recovery. Together, the two comparisons support the use of MP-GLS for the
controlled tests in this work while identifying response-aware foreground
modelling, rather than the choice between complex and real least-squares
compression, as the dominant limitation under realistic model mismatch.

% Source: section_5_7_noise_crosstalk.tex
\subsection{Correlated noise and additive contamination}
\label{subsec:noise_crosstalk}

The matched analysis assumes that the thermal-noise contributions from
different baselines are independent. Receiver noise and coupling between
array elements can violate this assumption and can also introduce additive
visibility structure \citep{venumadhav2016}. We examine these two effects
separately because they produce different statistical failures: zero-mean
correlated noise changes the sampling variance, whereas a coherent additive
term can bias the recovered signal directly.

We first introduce controlled correlations between visibility-noise samples
within each time--frequency--co-polarisation cell. The noise on baseline
$ab$ is written schematically as
\begin{equation}
  n_{ab}
  = \sqrt{1-\eta}\,e_{ab}
  + \sqrt{\eta}\,c_{ab},
\end{equation}
where $e_{ab}$ is the independent component, $c_{ab}$ is a correlated
component, and $\eta$ specifies the correlated fraction. We test a component
shared by all baselines, components shared by baselines containing the same
antenna, and components shared within bins of baseline length and
orientation. Independent realisations are drawn between reduced-data
cells, so this experiment isolates baseline-to-baseline correlations rather
than correlations across time, frequency, or co-polarisation. Propagating
each imposed baseline covariance through
Equation~\eqref{eq:general_noise_propagation} therefore changes the reduced
variances without producing off-diagonal reduced-cell covariances. Direct
baseline-level checks at 75 MHz in XX, with $\eta=0.01$, give empirical to
predicted variance ratios of 1.035, 0.980, and 0.986 for the common,
shared-antenna, and baseline-bin structures, respectively. These are
finite-sample spot checks; the following coverage tests remain conditional
on the specified Gaussian correlation models.

For each case, we compare the reference analysis, which retains the
independent-noise variance, with an analysis using the variance obtained by
propagating the imposed baseline covariance through the temperature
estimator. Table~\ref{tab:correlated_noise} gives representative results for
the fully common component, based on 500 noise realisations per configuration.
We use the amplitude pull $z_A$ defined in
Equation~\eqref{eq:amplitude_pull}.
The ensemble mean remains consistent with the injected amplitude in both
analyses. However, when the correlation is ignored, the reported uncertainty
becomes too small: at $\eta=0.01$ the pull standard deviation is 1.651 and
the nominal 68 per cent interval covers the truth in only 45.6 per cent of
the realisations. Propagating the correlated variance restores the pull
width, coverage, and reduced chi-square to their expected values. The same
qualitative behaviour is found for the other tested correlation structures,
although its magnitude depends on how their baseline covariance projects
through the monopole kernel.

\begin{table*}[t]
  \centering
  \caption{Effect of a baseline-common correlated-noise component. The
  independent analysis retains the thermal variance used in the matched
  model, whereas the propagated analysis uses the variance implied by the
  imposed visibility covariance. Each row contains 500 noise realisations.}
  \label{tab:correlated_noise}
  \begin{tabular}{lccccc}
    \hline
    $\eta$ & Noise treatment & $\operatorname{std}(z_A)$ &
    68 per cent coverage & 95 per cent coverage &
    $\langle\chi^2_{\rm red}\rangle$ \\
    \hline
    0.01 & Independent & 1.651 & 45.6 per cent & 74.4 per cent & 2.293 \\
    0.01 & Propagated  & 0.973 & 69.4 per cent & 96.6 per cent & 1.000 \\
    0.10 & Independent & 4.344 & 18.4 per cent & 35.4 per cent & 13.93 \\
    0.10 & Propagated  & 0.981 & 67.8 per cent & 95.8 per cent & 1.000 \\
    \hline
  \end{tabular}
\end{table*}

We next add a deterministic contaminant directly to the simulated
cross-correlations,
\begin{equation}
  V_{ab}^{\rm obs}(t,\nu)
  = V_{ab}^{\rm sky}(t,\nu)
  + V_{ab}^{\rm add}(t,\nu)
  + n_{ab}(t,\nu).
\end{equation}
The contaminant is constructed on the actual baseline ordering and then
passed through the same short-baseline selection and temperature reduction
as the sky visibility. We consider three baseline envelopes: a common value
on all selected baselines, an exponentially decaying envelope favouring
the shortest baselines with a $2~\mathrm{m}$ decay scale, and a phase pattern
aligned with the monopole kernel.
For each envelope we test constant, sinusoidal, and delay-like spectra, both
with and without a six-hour modulation. The amplitude is quoted as the RMS
after compression to the reduced-temperature domain. The precise envelopes,
spectra, amplitude grid, and noise seeds are given in
Appendix~\ref{app:additive_tests}.

Table~\ref{tab:additive_contamination} reports, for each baseline envelope,
the most sensitive spectral and temporal morphology in the tested grid. The
listed value is the compressed RMS at which the deterministic null-signal
fit reaches $|\widehat A_{21}|=\sigma_A$. The thresholds range from 0.245 to
$0.600~\mathrm{mK}$. The same displacement is recovered in the
foreground-only and foreground-plus-signal tests, as expected from the
linearity of the estimator. Consequently, this term can produce a false
global-signal amplitude when no signal is injected. Its effect cannot be
specified by an RMS alone: the threshold changes with the baseline,
frequency, and time dependence of the contaminant, and reducing
$\rho_{\max}$ is not uniformly protective.

\begin{table}[t]
  \centering
  \caption{Compressed additive-contamination RMS producing a deterministic
  $1\sigma_A$ null-signal amplitude. Each row gives the most sensitive
  spectral and temporal morphology found for that baseline envelope.
  The detection template is the standard \textsc{globalemu} benchmark;
  other benchmark shapes are compared in
  Appendix~\ref{app:revision_diagnostics}.}
  \label{tab:additive_contamination}
  \begin{tabular}{lcc}
    \hline
    Baseline envelope & Spectral/time morphology & RMS (mK) \\
    \hline
    Uniform       & Constant, stable        & 0.245 \\
    Short-baseline weighted & 50-ns delay, stable & 0.300 \\
    Kernel-aligned & Constant, stable    & 0.600 \\
    \hline
  \end{tabular}
\end{table}

These experiments distinguish two requirements. Baseline-correlated,
zero-mean noise requires its covariance to be propagated in order to obtain
calibrated uncertainties, but covariance modelling alone cannot remove a
coherent additive bias. The additive tests are controlled, response-aware
crosstalk proxies; they are not electromagnetic simulations of mutual
coupling. A physical mutual-coupling prediction would require coupled
embedded-element beams and a receiver-noise network model, neither of which
is available in the present simulation. In that description, changes to the
sky response, crosstalk, and receiver-noise covariance are linked; varying
them independently here is a diagnostic decomposition, not an assertion
that they are physically independent. The reported values are therefore
morphology-dependent sensitivity thresholds rather than SKA-Low hardware
requirements.

\section{Discussion}
\label{sec:discussion}

This work provides a controlled station-level test of global 21-cm signal
recovery using short-spacing cross-correlations. Under matched assumptions,
the complete analysis chain correctly recovers the injected signal and its
thermal-noise uncertainty. The pull distributions, coverage probabilities,
and reduced chi-square values are consistent with the adopted noise model.
These tests establish the internal consistency of the simulation and
extraction pipeline and provide a reference for interpreting the subsequent
mismatch experiments.

The estimator comparison shows a clear trade-off between statistical
information and data compression. Direct visibility-domain GLS gives the
smallest uncertainty in the matched two-template problem. The monopole
projection reduces approximately $9.6\times10^7$ real visibility values to
36,720 temperature measurements while retaining 51.9 per cent of the
visibility-domain Fisher information. Its signal-amplitude uncertainty is
larger by a factor of 1.39, but the reduced data can be reused efficiently for
different signal templates, foreground models, and systematic tests. The
close agreement between the complex projection and the corresponding
real-visibility regression results from the nearly real response of the
selected short baselines and need not apply to other arrays or baseline
ranges \citep{presley2015measuring,mckinley2020all}. The baseline tests further
show that modest changes around $\rho_{\max}=1$ do not alter the matched
recovery: extending the cut to $\rho_{\max}=1.2$ improves the thermal
uncertainty by only 6.0 per cent.

The signal-mismatch tests distinguish pipeline validation from physical
signal inference. Fitting only the amplitude of a fixed template gives an
unbiased result when the assumed and injected waveforms match. When their
shapes differ, the fitted amplitude measures their noise-weighted overlap
after accounting for the foreground and cannot be interpreted directly as
the physical absorption depth. A finite template bank relaxes the
fixed-shape assumption. For the withheld \textsc{globalemu} holdouts, the median
absolute errors in trough frequency and depth are $1.50~\mathrm{MHz}$ and
$5.30~\mathrm{mK}$, respectively, with a median waveform RMS error of
$8.15~\mathrm{mK}$. Because the bank and holdout signals come from the same
emulator population, these results demonstrate recovery within that model
family rather than a model-independent reconstruction. Searches over multiple
templates must also be calibrated for the look-elsewhere effect.

Foreground mismatch produces substantially larger biases. The matched
GSM2016 foreground template includes the same sky and interferometric
response used to generate the reference data, so it is a controlled
best-case benchmark rather than a realistic blind foreground model. When the
simulated foreground contains a spectral change that is absent from the fit,
perturbations with an exponent amplitude of only $10^{-4}$ produce signal
biases of approximately $25$--$46\,\sigma_A$. This sensitivity arises because
even a small residual from the much brighter foreground can exceed the global
signal and partially resemble its spectrum.

Adding foreground terms that resemble the imposed modelling error suppresses
these biases by several orders of magnitude. The resulting increase in
$\sigma_A$ ranges from 0.3 per cent for a global linear correction to
58.4 per cent for a quadratic correction, demonstrating a direct trade-off
between robustness and statistical precision.
This improvement does not generalise to spatially varying errors:
the three-region experiment retains substantial signal bias after global
quadratic or cubic corrections, and extra freedom can increase the bias
despite reducing the residual. Foreground flexibility must address the
structure of the response error, not only its global spectral order.
In the present simulation,
the tested low-order one-dimensional smooth functions cannot describe the combined
spectral structure of the GSM2016 sky and the chromatic short-baseline
response. Their extreme recovered amplitudes are accompanied by very large
reduced chi-square values and therefore indicate an obvious model failure
rather than a credible signal detection. These results favour foreground
models that include the instrumental response, together with targeted
flexibility and explicit goodness-of-fit tests.

The beam-mismatch tests show that the dominant bias arises from residual
foreground structure. In signal-only tests, the perturbed beams have a
negligible effect on the recovery of the spatially uniform signal. In the
full analysis, however, the same perturbations change the foreground
response, leaving residual structure that is partially attributed to the
global signal. Correct recovery of a uniform test signal therefore does not
by itself guarantee an unbiased measurement in the presence of foregrounds.
Additional foreground freedom helps only when it can describe the structure
introduced by the beam error.

The noise experiments distinguish incorrect uncertainty estimates from
coherent contamination. Zero-mean correlations between baselines do not bias
the ensemble-mean signal amplitude in the tested model, but ignoring them
underestimates $\sigma_A$ and produces poor statistical coverage. Propagating
the imposed covariance restores the expected pull width, coverage, and
reduced chi-square. A coherent additive term behaves differently: it can
project directly onto the signal template and produce a non-zero recovered
amplitude even when no signal is present. The tested contaminants reach a
$1\sigma_A$ displacement at compressed RMS levels of
$0.245$--$0.600~\mathrm{mK}$ for the standard benchmark's detection
template; the cross-benchmark comparison is given in
Appendix~\ref{app:revision_diagnostics}. Such contamination cannot be corrected by noise
covariance modelling alone and must instead be identified, modelled, or
removed separately \citep{venumadhav2016}.

The simulations are limited to a single station, an isolated-element
numerical beam, an unpolarised GSM2016 foreground, and one drift-scan
configuration. The regional test introduces spatially varying spectral
errors, but three prescribed regions are not a complete description of sky
uncertainty or an independent-sky validation. The analysis does not include coupled embedded-element
responses, polarisation leakage, ionospheric variability, calibration errors,
or residual radio-frequency interference (RFI)\@. The reported uncertainties and sensitivity thresholds are
therefore conditional on the controlled models considered here. Within this
scope, the results provide a reference for assessing how signal, foreground,
instrument, and noise-model errors propagate through a short-spacing
global-signal analysis.

\section{Conclusions}
\label{sec:conclusions}

We have developed and tested a global 21-cm signal extraction pipeline using
cross-correlations between the 256 elements of a simulated SKA-Low station.
A numerical response to a spatially uniform sky is used to combine the
selected cross-correlations into one monopole-equivalent temperature for each
observing time, frequency channel, and XX or YY product. The foreground and
global-signal templates are then fitted jointly using noise-weighted linear
least squares. Under matched assumptions, the pipeline correctly recovers the
injected signal and its thermal-noise uncertainty.

The recovery becomes sensitive when the signal, foreground, beam, or noise
model used in the analysis differs from that in the data. Within the tested
model families, signal-shape uncertainty can be explored using
likelihood-calibrated template banks.
Foreground and beam errors require a model that can reproduce the resulting
changes in the reduced foreground response, with an unavoidable trade-off
between bias reduction and statistical precision. Correlations in the noise
must be included when calculating parameter uncertainties, whereas coherent
additive contamination requires separate modelling or rejection.

Short-spacing interferometry therefore provides a useful framework for
testing global 21-cm signal recovery, although success under matched
assumptions alone does not demonstrate observational robustness. In the
present analysis, the main challenge is the accurate modelling of the
foreground and instrumental contamination rather than thermal sensitivity
alone. These conclusions are conditional on the idealised,
uncoupled-element response. A self-consistent treatment of mutual coupling
and its associated instrumental effects remains an important task for
future work.

\appendix
\renewcommand{\thefigure}{\thesection\arabic{figure}}
\renewcommand{\thetable}{\thesection\arabic{table}}
\section{Configuration of the controlled validation tests}
\label{app:validation_tests}

This appendix records the detailed configurations of the template-bank,
beam-mismatch, and additive-contamination tests. These settings are separated
from the main text because they define the numerical experiments but are not
needed to follow the principal results.

\subsection{Global-signal template banks}
\label{app:signal_banks}

The flattened-Gaussian bank contains all combinations of
\begin{equation}
  \nu_0=65,66,\ldots,90~\mathrm{MHz},\qquad
  w=10,12,\ldots,30~\mathrm{MHz},
\end{equation}
and $\tau\in\{2,4,7,10,20\}$, giving 1430 templates. Each template is
normalised to unit trough depth, and its amplitude and the foreground
amplitude are profiled analytically. The off-grid set contains the 45
combinations formed from
\begin{equation}
  \begin{aligned}
    \nu_0 &\in \{67.5,72.5,78.5,84.5,89.5\}~\mathrm{MHz},\\
    w     &\in \{11,17,23\}~\mathrm{MHz},\\
    \tau  &\in \{3,7,15\},
  \end{aligned}
\end{equation}
all with a depth of $150~\mathrm{mK}$. Six additional cases use
$\nu_0\in\{72.5,78.5,84.5\}~\mathrm{MHz}$,
$w=17~\mathrm{MHz}$, $\tau=7$, and depths of either 50 or
$300~\mathrm{mK}$.

The \textsc{globalemu} population was generated with NumPy random seed
20260717. The parameters $f_\star$, $V_c$, and $f_X$ were sampled
log-uniformly over $[10^{-4},0.5]$, $[4.2,100]~\mathrm{km\,s^{-1}}$, and
$[10^{-6},10^3]$, respectively. The parameters $\tau_{\rm CMB}$, $\alpha$,
$\nu_{\min}$, and $R_{\rm mfp}$ were sampled uniformly over
$[0.0400,0.1738]$, $[1.0,1.5]$, $[0.1,3.0]~\mathrm{keV}$, and
$[10,50]~\mathrm{cMpc}$, respectively. Spectra were initially evaluated on a
$0.25~\mathrm{MHz}$ grid over $50$--$100~\mathrm{MHz}$ and then interpolated
onto the analysis frequencies.

A candidate was retained when its absorption minimum lay between 55 and
$90~\mathrm{MHz}$ and its trough depth was between 30 and
$300~\mathrm{mK}$. The first 500 accepted candidates were assigned in
acceptance order, without overlap or reshuffling, to a 100-spectrum bank, a
100-spectrum development set, a 200-spectrum holdout set, and a 100-spectrum
spare set. The 500 accepted spectra were obtained after examining 1558
candidates. Only the bank and holdout subsets enter the results reported in
Section~\ref{subsec:signal_mismatch}.

\subsection{Beam perturbations}
\label{app:beam_perturbations}

Each beam test is a direct full-sky \textsc{oskar} rerun. The perturbed
foreground and uniform-sky visibilities are generated on the same frequency,
time, and baseline grids as the reference data and are reduced with the
nominal response kernel. The numerical-beam tests multiply the voltage
pattern by
\begin{equation}
  E'(\theta,\phi,\nu)
  =
  E(\theta,\phi,\nu)\exp[-q(\nu)\theta^2],
  \label{eq:appendix_beam_taper}
\end{equation}
where $\theta$ is the zenith angle. For a static taper, $q(\nu)=q_0$; for a
chromatic taper, $q(\nu)=q_{\rm edge}x^2$, where
\begin{equation}
  x=\frac{\nu-75~\mathrm{MHz}}{25~\mathrm{MHz}}.
\end{equation}
The static taper is evaluated at
$q_0\in\{10^{-7},10^{-6},10^{-5}\}~\mathrm{rad}^{-2}$, while the chromatic taper uses
$q_{\rm edge}\in
\{3\times10^{-8},6\times10^{-8},10^{-7},10^{-6}\}~\mathrm{rad}^{-2}$.
The reported equivalent taper is the voltage loss at the horizon,
$1-\exp[-q(\pi/2)^2]$, expressed in parts per million.

The receptor-orientation test assigns independent zero-mean Gaussian
orientation offsets to X and Y, fixed for the full simulation. The configured
RMS values are
\begin{equation}
  \{10^{-4},3\times10^{-4},10^{-3}\}~\mathrm{deg},
\end{equation}
with random seeds 31415 and 27182 for X and Y, respectively.

The pointing and width tests use a separately matched circular Gaussian beam
with a configured reference FWHM of $90^\circ$ at $75~\mathrm{MHz}$. Static pointing offsets
are applied north--south, while chromatic offsets are applied east--west as
$\Delta\theta(\nu)=\Delta\theta_{100}x$. The sampled offsets are
\begin{equation}
  \begin{aligned}
    \Delta\theta_{\rm static}
      &\in\{-10^{-4},10^{-4},10^{-3}\}~\mathrm{deg},\\
    \Delta\theta_{100}
      &\in\{-10^{-4},10^{-4},10^{-2},2\times10^{-2}\}~\mathrm{deg}.
  \end{aligned}
\end{equation}
The common fractional width error is constant for the static test and is
$d(\nu)=d_{100}x$ for the chromatic test, with sampled values
\begin{equation}
  \begin{aligned}
    d_{\rm static}
      &\in \{-10^{-4},-10^{-5},-10^{-6},10^{-4}\},\\
    d_{100}
      &\in \{-10^{-4},-10^{-5},-10^{-6},-10^{-7},10^{-4}\}.
  \end{aligned}
\end{equation}
The differential-width test instead uses
$\mathrm{FWHM}_X=\mathrm{FWHM}_0(1+d)$ and
$\mathrm{FWHM}_Y=\mathrm{FWHM}_0(1-d)$, with
\begin{equation}
  d\in\{10^{-6},10^{-5},10^{-4}\}.
\end{equation}

For each family, the deterministic value of
$|\widehat A_{21}-A_{\rm inj}|/\sigma_A$ is evaluated on the sampled grid.
For signed perturbations, the larger absolute bias at a given perturbation
magnitude is used. A reported $1\sigma_A$ threshold is obtained by
interpolating linearly in the logarithms of perturbation magnitude and
absolute bias between the two simulations that bracket unity. Thresholds
requiring extrapolation are not included in Table~\ref{tab:beam_mismatch}.
Pointing and orientation values are converted from degrees to arcseconds.
Fractional width errors are converted as $90^\circ|d|$, representing
changes in the configured reference FWHM at 75 MHz. The software additionally
scales its width parameter by $75~\mathrm{MHz}/\nu$ before evaluating the
Gaussian pattern; thus the chromatic row quotes the reference-width
equivalent of $d_{100}$, not the directly scaled width change at 100 MHz.%
\footnote{The frequency scaling is specified in the version 2.11.1
implementation:\ \url{https://github.com/OxfordSKA/OSKAR/blob/2.11.1/oskar/telescope/station/src/oskar_station_beam.c}.}

The full grid is evaluated with $N_{\rm side}=64$. The beam is evaluated at
each HEALPix direction, so the pixel size does not impose a minimum pointing
or width perturbation. These beam diagnostics use a separately matched
nominal foreground and signal response. The \textsc{oskar} bandwidth-smearing
setting is 1 MHz for both nominal and perturbed responses, whereas the
reference sky calculations in Section~\ref{Simulation} use monochromatic
channel-centre responses. No bandwidth change is introduced as a beam
perturbation. Two representative static perturbations were repeated
at 24 hourly samples with $N_{\rm side}=64$ and 128. Relative to the
$N_{\rm side}=128$ calculation, the
foreground-response difference at $N_{\rm side}=64$ changes by at most
$4.57\times10^{-4}$ in relative RMS, while the recovered signal bias changes
by at most $2.11\times10^{-4}\,\sigma_A$.

\subsection{Additive-contamination tests}
\label{app:additive_tests}

The additive term is written as
\begin{equation}
  V^{\rm add}_{b,p}(t,\nu)
  =
  a\,g_{b,p}(\nu)\,s(\nu)\,h(t),
  \label{eq:appendix_additive_model}
\end{equation}
where $a$ sets the overall amplitude. Three baseline factors are used. The
uniform case has $g_{b,p}=1$. The short-baseline-weighted case has
\begin{equation}
  g_{b,p}(\nu)
  =
  \exp\left[-\frac{b-b_{\min}(\nu)}{2~\mathrm{m}}\right],
\end{equation}
where $b_{\min}(\nu)$ is the shortest baseline selected at that frequency.
The kernel-aligned case uses
\begin{equation}
  g_{b,p}(\nu)
  =
  \frac{K^{(0)}_{b,p}(\nu)}
       {|K^{(0)}_{b,p}(\nu)|},
\end{equation}
with zero assigned when the kernel amplitude vanishes.

The tested spectral factors are
\begin{align}
  s(\nu)&=1,\\
  s(\nu)&=\cos\left[
    \frac{2\pi(\nu-75~\mathrm{MHz})}{P}
  \right],
  \qquad P\in\{5,10,20\}~\mathrm{MHz},\\
  s(\nu)&=\exp(2\pi\mathrm{i}\nu\tau_{\rm d}),
  \qquad \tau_{\rm d}\in\{10,50,100\}~\mathrm{ns}.
\end{align}
Each spectrum is either stable, $h(t)=1$, or modulated as
\begin{equation}
  h(t)=1+0.5\cos\left(\frac{2\pi t}{6~\mathrm{h}}\right).
\end{equation}
Every combination is constructed on the actual baseline ordering and passed
through the same baseline selection and temperature compression as the sky
visibilities.

For each morphology, $a$ is chosen to give a reduced-temperature RMS of
$0.1$, $0.3$, 1, 3, 10, 30, or $100~\mathrm{mK}$ over the fitted cells.
At each RMS, the largest absolute bias over the spectral and temporal
families defines the envelope for that baseline pattern. The $1\sigma_A$
threshold is obtained by log--log interpolation across the bracketing RMS
values. The deterministic calculations use no random realisation; the
accompanying noise screen uses seeds 1001--1020. These tests define
controlled additive morphologies and do not represent an electromagnetic
simulation of mutual coupling.

\input{revision_diagnostics}

\section*{Acknowledgements}
This work was supported by the National SKA Program of China (No.\ 2025SKA0160100).
This work was also supported by the National Natural Science
Foundation of China (NSFC) under Grants 12673113 and 12673114.
ChatGPT was used for language editing and code
improvement. All scientific content and conclusions are the responsibility of the authors.

\section*{Data Availability}
The analysis programs, simulation configurations, compact input products,
and summary results for the reference analysis are publicly available at
\url{https://github.com/ayaouniya/ska-low-global-21cm}. The full
\textsc{oskar} visibility products are available from the corresponding
author upon reasonable request. The additional compact products and
scripts for the spatial-foreground and cross-benchmark systematic tests are
also available from the corresponding author.

\bibliographystyle{pasa-mnras}
\bibliography{bibtex}
\end{document}

%% file: revision2_joint_fit_table.tex
% Generated from existing seed-1001 joint fits; no new sky/noise simulation.
\begin{table*}[t]
\centering
\caption{Joint signal and foreground fits for the saved seed-1001
realisations shown in Figures~\ref{fig:matched_validation_suite}
and~\ref{fig:matched_all_benchmarks}. Both injected amplitudes are unity.
The foreground offset and its uncertainty are scaled by $10^8$, and
the covariance by $10^{10}$, for readability. Here
$r=\operatorname{Cov}(A_{21},a_{\rm FG})/(\sigma_A\sigma_a)$.
All uncertainties and covariances are from the joint two-parameter fit
and are conditional on the matched sky, response and thermal-noise model.}
\label{tab:matched_joint_parameters}
{
\begin{tabular}{lrrrrrr}\hline
Benchmark & $\widehat A_{21}$ & $\sigma_A$ &
$10^8(\widehat a_{\rm FG}-1)$ & $10^8\sigma_a$ &
$10^{10}\operatorname{Cov}(A_{21},a_{\rm FG})$ & $r$ \\\hline
EDGES-like & 0.999242 & 0.0004567 & 1.480 & 5.894 & 0.1468 & 0.545 \\
Standard & 0.995901 & 0.002388 & -8.001 & 9.942 & 2.060 & 0.868 \\
Moderate & 0.996127 & 0.003114 & -4.225 & 10.16 & 2.765 & 0.874 \\
Shallow & 0.994489 & 0.003772 & 6.118 & 4.963 & 0.1793 & 0.096 \\
\hline\end{tabular}}
\end{table*}

%% file: revision_diagnostics.tex
\section{Supplementary checks}
\label{app:revision_diagnostics}

\begin{figure*}[t]
  \centering
  \includegraphics[width=\textwidth]{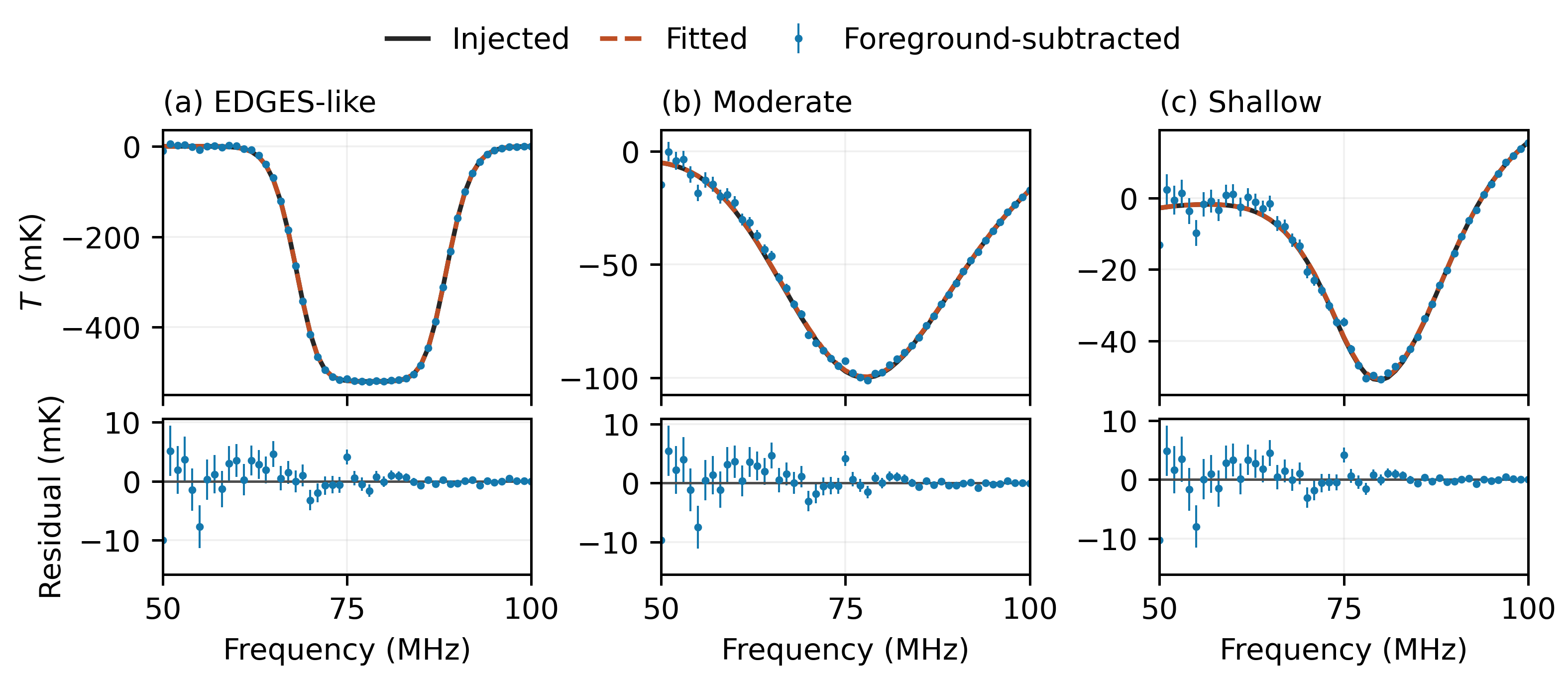}
  \caption{Matched recovery and residuals for the three additional
  benchmarks. Points are frequency averages after foreground subtraction;
  error bars show their propagated thermal-noise scale, not foreground-fit
  uncertainty. All panels use seed 1001.}
  \label{fig:matched_all_benchmarks}
\end{figure*}

These checks retain the reference band, baseline selection and noise
model. Figure~\ref{fig:matched_all_benchmarks} supplements
Figure~\ref{fig:matched_validation_suite} with the other three benchmarks,
using the same seed, 1001. All fits retain the unaveraged data vector.

Tables~\ref{tab:beam_benchmark_tolerances}
and~\ref{tab:additive_benchmark_tolerances} extend the standard-template
tolerances to all four benchmarks. Every beam threshold is bracketed by
direct simulations; each additive threshold minimises over the 14 tested
spectral--temporal choices for that baseline envelope. These conditional
tolerances are not hardware requirements. Rescaling a fixed template changes
both its additive amplitude bias and uncertainty equally, leaving
$|\Delta A|/\sigma_A$ unchanged, as verified by doubling each template.
The additive differences therefore reflect spectral shape and foreground
degeneracy, not depth alone. Signal-transfer errors can also depend on the
injected amplitude.

\input{revision_systematic_tables.tex}

\begin{figure*}[t]
  \centering
  \includegraphics[width=0.8\textwidth]{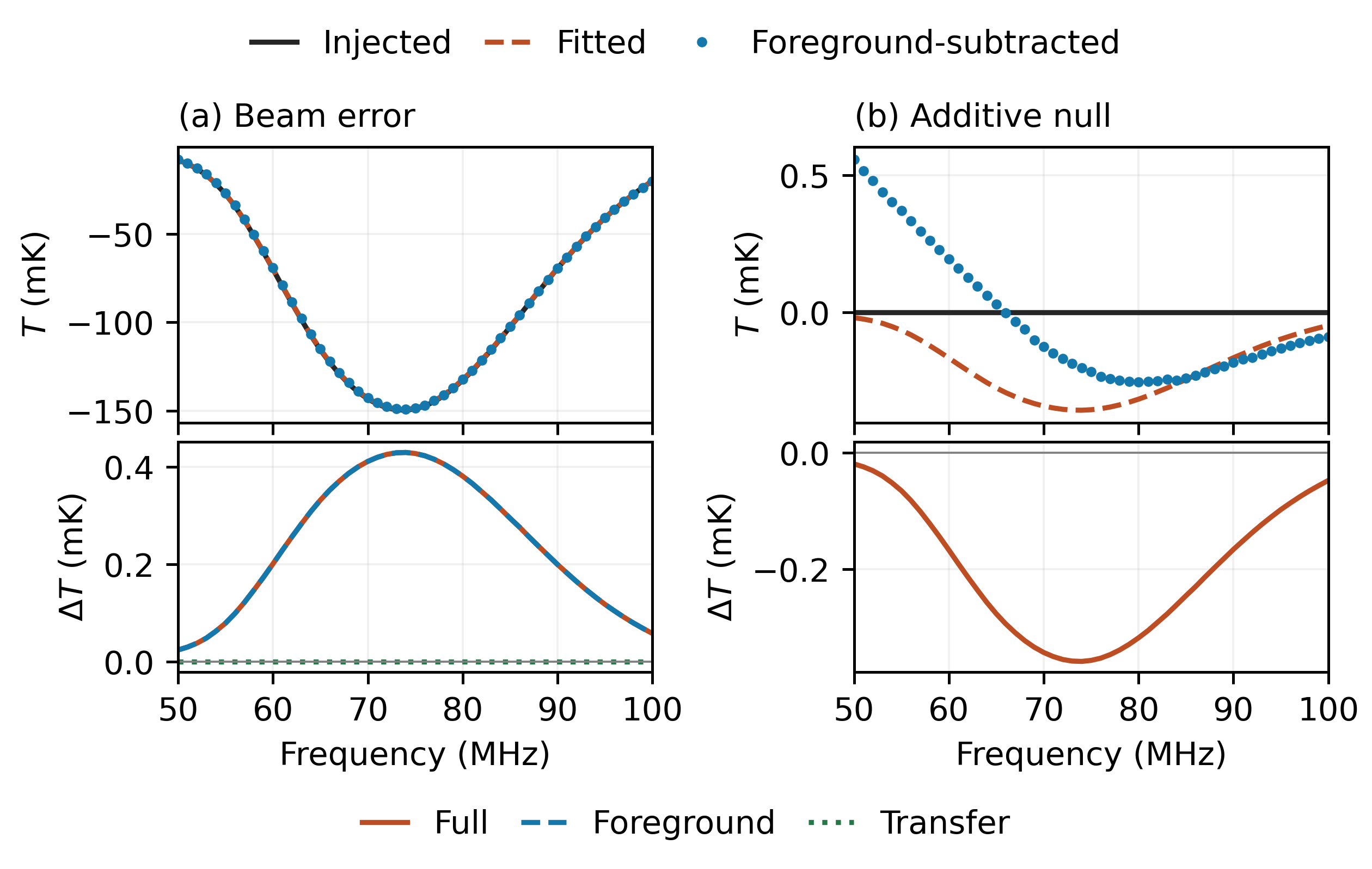}
  \caption{Recovery with (a) beam error and (b) additive contamination.
  Upper panels show injected and fitted spectra and foreground-subtracted
  averages corrected for the reference monopole response; lower panels show
  fitted minus injected signals. The beam
  difference is also decomposed into foreground and transfer branches.
  No random noise is added; vertical scales differ between columns.}
  \label{fig:systematic_recovery_examples}
\end{figure*}

For the standard benchmark, Figure~\ref{fig:systematic_recovery_examples}
illustrates a numerical-beam
chromatic taper ($q_{\rm edge}=10^{-7}~\mathrm{rad}^{-2}$,
$1.20\sigma_A$ bias) and the uniform, constant, time-stable additive
contaminant at its $1\sigma_A$ null threshold. The beam bias is dominated by
its foreground-response error; the additive term produces a false signal.
These fixed-shape amplitude fits are not unrestricted waveform reconstructions.

%% file: revision_systematic_tables.tex
% Generated by export_revision_tables.py; do not edit numeric cells manually.
\begin{table*}[t]
\centering
\caption{Benchmark-dependent $1\sigma_A$ beam tolerances. All fits include the foreground and a unit-amplitude native signal. Perturbations are defined in Appendix~\ref{app:beam_perturbations}. Widths are changes in the configured 75-MHz reference-width parameter; chromatic coefficients are evaluated at 100 MHz before intrinsic frequency scaling. All rows fit one global foreground amplitude, except the final row, which allows separate amplitudes for each time and co-polarisation.}
\label{tab:beam_benchmark_tolerances}
{
\begin{tabular}{lrrrr}\hline
Perturbation & EDGES-like & Standard & Moderate & Shallow \\\hline
Static voltage taper (ppm) & 1.63 & 0.791 & 0.594 & 4.13 \\
Chromatic voltage taper (ppm) & 0.175 & 0.206 & 0.264 & 0.148 \\
X/Y orientation RMS (arcsec) & 1.27 & 2.05 & 1.47 & 0.658 \\
Static Gaussian pointing (arcsec) & 1.47 & 1.22 & 1.17 & 1.97 \\
Chromatic Gaussian pointing (arcsec) & 38.2 & 21.3 & 20.7 & 16.1 \\
Static Gaussian width (arcsec) & 21.3 & 13.7 & 2.34 & 2.96 \\
Chromatic Gaussian width (arcsec) & 0.810 & 0.671 & 0.604 & 1.23 \\
Differential X/Y width (arcsec) & 4.08 & 2.52 & 2.49 & 7.25 \\
Differential width, grouped fit (arcsec) & 17.3 & 21.4 & 19.8 & 17.5 \\
\hline\end{tabular}}
\end{table*}

\begin{table*}[t]
\centering
\caption{Benchmark-dependent null-signal additive thresholds in compressed RMS mK. Each entry is the minimum $1\sigma_A$ threshold over the tested spectral and temporal morphologies for that baseline envelope. The minimising morphology may differ between benchmarks; the full grid is retained in the compact results.}
\label{tab:additive_benchmark_tolerances}
{
\begin{tabular}{lrrrr}\hline
Baseline envelope & EDGES-like & Standard & Moderate & Shallow \\\hline
Uniform & 0.141 & 0.245 & 0.212 & 0.166 \\
Short-baseline weighted & 0.165 & 0.300 & 0.268 & 0.194 \\
Kernel aligned & 0.451 & 0.600 & 0.517 & 0.541 \\
\hline\end{tabular}}
\end{table*}

%% file: pasguide.bbl
\begin{thebibliography}{}
\makeatletter
\relax
\def\mn@urlcharsother{\let\do\@makeother \do\$\do\&\do\#\do\^\do\_\do\%\do\~}
\def\mn@doi{\begingroup\mn@urlcharsother \@ifnextchar [ {\mn@doi@} {\mn@doi@[]}}
\def\mn@doi@[#1]#2{\def\@tempa{#1}\ifx\@tempa\@empty \href {http://dx.doi.org/#2} {doi:#2}\else \href {http://dx.doi.org/#2} {#1}\fi \endgroup}
\def\mn@eprint#1#2{\mn@eprint@#1:#2::\@nil}
\def\mn@eprint@arXiv#1{\href {http://arxiv.org/abs/#1} {{\tt arXiv:#1}}}
\def\mn@eprint@dblp#1{\href {http://dblp.uni-trier.de/rec/bibtex/#1.xml} {dblp:#1}}
\def\mn@eprint@#1:#2:#3:#4\@nil{\def\@tempa {#1}\def\@tempb {#2}\def\@tempc {#3}\ifx \@tempc \@empty \let \@tempc \@tempb \let \@tempb \@tempa \fi \ifx \@tempb \@empty \def\@tempb {arXiv}\fi \@ifundefined {mn@eprint@\@tempb}{\@tempb:\@tempc}{\expandafter \expandafter \csname mn@eprint@\@tempb\endcsname \expandafter{\@tempc}}}

\bibitem[\protect\citeauthoryear{Barry et~al.,}{Barry et~al.}{2019}]{barry2019improving}
Barry N.,  et~al., 2019, \mn@doi [ApJ] {10.3847/1538-4357/ab40a8}, 884, 1

\bibitem[\protect\citeauthoryear{Bernardi, McQuinn  \& Greenhill}{Bernardi et~al.}{2015}]{bernardi2015foreground}
Bernardi G.,  McQuinn M.,   Greenhill L.~J.,  2015, \mn@doi [ApJ] {10.1088/0004-637X/799/1/90}, 799, 90

\bibitem[\protect\citeauthoryear{Bevins, Handley, Fialkov, de Lera~Acedo, Greenhill  \& Price}{Bevins et~al.}{2021a}]{bevins2021maxsmooth}
Bevins H. T.~J.,  Handley W.~J.,  Fialkov A.,  de Lera~Acedo E.,  Greenhill L.~J.,   Price D.~C.,  2021a, \mn@doi [MNRAS] {10.1093/mnras/stab152}, 502, 4405

\bibitem[\protect\citeauthoryear{Bevins, Handley, Fialkov, de Lera~Acedo  \& Javid}{Bevins et~al.}{2021b}]{bevins2021}
Bevins H. T.~J.,  Handley W.~J.,  Fialkov A.,  de Lera~Acedo E.,   Javid K.,  2021b, \mn@doi [MNRAS] {10.1093/mnras/stab2737}, 508, 2923

\bibitem[\protect\citeauthoryear{Bevins, Fialkov, de Lera~Acedo, Handley, Singh, Subrahmanyan  \& Barkana}{Bevins et~al.}{2022}]{bevins2022astrophysical}
Bevins H. T.~J.,  Fialkov A.,  de Lera~Acedo E.,  Handley W.~J.,  Singh S.,  Subrahmanyan R.,   Barkana R.,  2022, \mn@doi [Nat. Astron.] {10.1038/s41550-022-01825-6}, 6, 1473

\bibitem[\protect\citeauthoryear{Bolli et~al.,}{Bolli et~al.}{2020}]{bolli2020skala}
Bolli P.,  et~al., 2020, \mn@doi [IEEE Open J. Antennas Propag.] {10.1109/OJAP.2020.2999109}, 1, 253

\bibitem[\protect\citeauthoryear{Bowman, Rogers  \& Hewitt}{Bowman et~al.}{2008}]{bowman2008toward}
Bowman J.~D.,  Rogers A. E.~E.,   Hewitt J.~N.,  2008, \mn@doi [ApJ] {10.1086/528675}, 676, 1

\bibitem[\protect\citeauthoryear{Bowman, Rogers, Monsalve, Mozdzen  \& Mahesh}{Bowman et~al.}{2018}]{bowman18}
Bowman J.~D.,  Rogers A. E.~E.,  Monsalve R.~A.,  Mozdzen T.~J.,   Mahesh N.,  2018, \mn@doi [Nature] {10.1038/nature25792}, 555, 67

\bibitem[\protect\citeauthoryear{Bye et~al.,}{Bye et~al.}{2026}]{bye2026eigsep}
Bye C.~H.,  et~al., 2026, \mn@doi [arXiv e-prints] {10.48550/arXiv.2602.02661}, p. arXiv:2602.02661

\bibitem[\protect\citeauthoryear{Cohen, Fialkov, Barkana  \& Lotem}{Cohen et~al.}{2017}]{cohen2017}
Cohen A.,  Fialkov A.,  Barkana R.,   Lotem M.,  2017, \mn@doi [MNRAS] {10.1093/mnras/stx2065}, 472, 1915

\bibitem[\protect\citeauthoryear{Cohen, Fialkov, Barkana  \& Monsalve}{Cohen et~al.}{2020}]{cohen2020}
Cohen A.,  Fialkov A.,  Barkana R.,   Monsalve R.~A.,  2020, \mn@doi [MNRAS] {10.1093/mnras/staa1530}, 495, 4845

\bibitem[\protect\citeauthoryear{DiLullo, Taylor  \& Dowell}{DiLullo et~al.}{2020}]{2020JAI.....950008D}
DiLullo C.,  Taylor G.~B.,   Dowell J.,  2020, \mn@doi [J. Astron. Instrum.] {10.1142/S2251171720500087}, 09, 2050008

\bibitem[\protect\citeauthoryear{Furlanetto, Oh  \& Briggs}{Furlanetto et~al.}{2006}]{furlanetto2006cosmology}
Furlanetto S.~R.,  Oh S.~P.,   Briggs F.~H.,  2006, \mn@doi [Phys. Rep.] {10.1016/j.physrep.2006.08.002}, 433, 181

\bibitem[\protect\citeauthoryear{G{\'o}rski, Hivon, Banday, Wandelt, Hansen, Reinecke  \& Bartelmann}{G{\'o}rski et~al.}{2005}]{gorski2005healpix}
G{\'o}rski K.~M.,  Hivon E.,  Banday A.~J.,  Wandelt B.~D.,  Hansen F.~K.,  Reinecke M.,   Bartelmann M.,  2005, \mn@doi [ApJ] {10.1086/427976}, 622, 759

\bibitem[\protect\citeauthoryear{Hothi et~al.,}{Hothi et~al.}{2021}]{2021MNRAS.500.2264H}
Hothi I.,  et~al., 2021, \mn@doi [MNRAS] {10.1093/mnras/staa3446}, 500, 2264

\bibitem[\protect\citeauthoryear{Kolopanis, Pober, Jacobs  \& McGraw}{Kolopanis et~al.}{2023}]{2023MNRAS.521.5120K}
Kolopanis M.,  Pober J.~C.,  Jacobs D.~C.,   McGraw S.,  2023, \mn@doi [MNRAS] {10.1093/mnras/stad845}, 521, 5120

\bibitem[\protect\citeauthoryear{Koopmans, Pritchard, Mellema  et~al.}{Koopmans et~al.}{2015}]{koopmans2015cosmic}
Koopmans L. V.~E.,  Pritchard J.,  Mellema G.,   et~al., 2015, in Advancing Astrophysics with the Square Kilometre Array ({AASKA14}). p.~001 (\mn@eprint {arXiv} {1505.07568}), \mn@doi{10.22323/1.215.0001}

\bibitem[\protect\citeauthoryear{Kyriakou, Bolli  \& Mezzadrelli}{Kyriakou et~al.}{2023}]{kyriakou2023suppresion}
Kyriakou G.,  Bolli P.,   Mezzadrelli L.,  2023, \mn@doi [Radio Sci.] {10.1029/2023RS007758}, 58, e2023RS007758

\bibitem[\protect\citeauthoryear{McKay, Subrahmanyan, Chippendale, Bolli, Kyriakou, Dunning  \& Ekers}{McKay et~al.}{2026}]{mckay2026ginan}
McKay L.,  Subrahmanyan R.,  Chippendale A.~P.,  Bolli P.,  Kyriakou G.,  Dunning A.,   Ekers R.,  2026, \mn@doi [Nat. Astron.] {10.1038/s41550-026-02888-5}

\bibitem[\protect\citeauthoryear{McKinley, Trott, Sokolowski, Wayth, Sutinjo, Patra, {Nambissan T.}  \& Ung}{McKinley et~al.}{2020}]{mckinley2020all}
McKinley B.,  Trott C.~M.,  Sokolowski M.,  Wayth R.~B.,  Sutinjo A.,  Patra N.,  {Nambissan T.} J.,   Ung D. C.~X.,  2020, \mn@doi [MNRAS] {10.1093/mnras/staa2804}, 499, 52

\bibitem[\protect\citeauthoryear{Mertens et~al.,}{Mertens et~al.}{2020}]{mertens2020improved}
Mertens F.~G.,  et~al., 2020, \mn@doi [MNRAS] {10.1093/mnras/staa327}, 493, 1662

\bibitem[\protect\citeauthoryear{Monsalve et~al.,}{Monsalve et~al.}{2024}]{monsalve2024mist}
Monsalve R.~A.,  et~al., 2024, \mn@doi [MNRAS] {10.1093/mnras/stae1138}, 530, 4125

\bibitem[\protect\citeauthoryear{Munshi et~al.,}{Munshi et~al.}{2024}]{munshi2024nenufar}
Munshi S.,  et~al., 2024, \mn@doi [A&A] {10.1051/0004-6361/202348329}, 681, A62

\bibitem[\protect\citeauthoryear{Paciga et~al.,}{Paciga et~al.}{2013}]{paciga2013simulation}
Paciga G.,  et~al., 2013, \mn@doi [MNRAS] {10.1093/mnras/stt753}, 433, 639

\bibitem[\protect\citeauthoryear{Patra, Subrahmanyan, Raghunathan  \& Udaya~Shankar}{Patra et~al.}{2013}]{patra2013saras}
Patra N.,  Subrahmanyan R.,  Raghunathan A.,   Udaya~Shankar N.,  2013, \mn@doi [Exp. Astron.] {10.1007/s10686-013-9336-3}, 36, 319

\bibitem[\protect\citeauthoryear{Philip et~al.,}{Philip et~al.}{2019}]{philip2019probing}
Philip L.,  et~al., 2019, \mn@doi [J. Astron. Instrum.] {10.1142/S2251171719500041}, 08, 1950004

\bibitem[\protect\citeauthoryear{Presley, Liu  \& Parsons}{Presley et~al.}{2015}]{presley2015measuring}
Presley M.~E.,  Liu A.,   Parsons A.~R.,  2015, \mn@doi [ApJ] {10.1088/0004-637X/809/1/18}, 809, 18

\bibitem[\protect\citeauthoryear{Rao, Shankar, Subrahmanyan  \& Singh}{Rao et~al.}{2023}]{2023Rao}
Rao M.~S.,  Shankar N.~U.,  Subrahmanyan R.,   Singh S.,  2023, \mn@doi [J. Astrophys. Astron.] {10.1007/s12036-023-09911-5}, 44, 24

\bibitem[\protect\citeauthoryear{Romeo, Metcalf  \& Pourtsidou}{Romeo et~al.}{2018}]{romeo2018}
Romeo A.,  Metcalf R.~B.,   Pourtsidou A.,  2018, \mn@doi [MNRAS] {10.1093/mnras/stx2733}, 474, 1787

\bibitem[\protect\citeauthoryear{{SKA Organisation}}{{SKA Organisation}}{2019}]{SKAO2019SimDatasets}
{SKA Organisation} 2019, {sim-datasets}: simulated {SKA1-Low} visibility data and telescope model, \url{https://gitlab.com/ska-telescope/sim/sim-datasets}

\bibitem[\protect\citeauthoryear{Shaw et~al.,}{Shaw et~al.}{2023}]{shaw2023probing}
Shaw A.~K.,  et~al., 2023, \mn@doi [J. Astrophys. Astron.] {10.1007/s12036-022-09889-6}, 44, 4

\bibitem[\protect\citeauthoryear{Singh, Subrahmanyan, Shankar  \& Raghunathan}{Singh et~al.}{2015}]{singh2015detection}
Singh S.,  Subrahmanyan R.,  Shankar N.~U.,   Raghunathan A.,  2015, \mn@doi [ApJ] {10.1088/0004-637X/815/2/88}, 815, 88

\bibitem[\protect\citeauthoryear{Singh et~al.,}{Singh et~al.}{2022}]{singh2022saras3}
Singh S.,  et~al., 2022, \mn@doi [Nat. Astron.] {10.1038/s41550-022-01610-5}, 6, 607

\bibitem[\protect\citeauthoryear{Sokolowski et~al.,}{Sokolowski et~al.}{2015}]{sokolowski2015bighorns}
Sokolowski M.,  et~al., 2015, \mn@doi [PASA] {10.1017/pasa.2015.3}, 32, e004

\bibitem[\protect\citeauthoryear{Sokolowski et~al.,}{Sokolowski et~al.}{2022}]{sokolowski2022sensitivity}
Sokolowski M.,  et~al., 2022, \mn@doi [PASA] {10.1017/pasa.2021.63}, 39, e015

\bibitem[\protect\citeauthoryear{Thekkeppattu, McKinley, Trott, Jones  \& Ung}{Thekkeppattu et~al.}{2022}]{thekkeppattu2022system}
Thekkeppattu J.~N.,  McKinley B.,  Trott C.~M.,  Jones J.,   Ung D. C.~X.,  2022, \mn@doi [PASA] {10.1017/pasa.2022.13}, 39, e018

\bibitem[\protect\citeauthoryear{Thekkeppattu, Trott  \& McKinley}{Thekkeppattu et~al.}{2023}]{thekkeppattu2023singular}
Thekkeppattu J.~N.,  Trott C.~M.,   McKinley B.,  2023, \mn@doi [MNRAS] {10.1093/mnras/stad522}, 520, 6040

\bibitem[\protect\citeauthoryear{Thompson, Moran  \& Swenson}{Thompson et~al.}{2017}]{thompson2017interferometry}
Thompson A.~R.,  Moran J.~M.,   Swenson G.~W.,  2017, Interferometry and Synthesis in Radio Astronomy, 3 edn.
Springer International Publishing, \mn@doi{10.1007/978-3-319-44431-4}

\bibitem[\protect\citeauthoryear{Thyagarajan, Jacobs, Bowman  et~al.}{Thyagarajan et~al.}{2015}]{thyagarajan2015widefield}
Thyagarajan N.,  Jacobs D.~C.,  Bowman J.~D.,   et~al., 2015, \mn@doi [ApJ] {10.1088/0004-637X/804/1/14}, 804, 14

\bibitem[\protect\citeauthoryear{Vedantham et~al.,}{Vedantham et~al.}{2015}]{vedantham2015lunar}
Vedantham H.~K.,  et~al., 2015, \mn@doi [MNRAS] {10.1093/mnras/stv746}, 450, 2291

\bibitem[\protect\citeauthoryear{Venumadhav, Chang, Dor{\'{e}}  \& Hirata}{Venumadhav et~al.}{2016}]{venumadhav2016}
Venumadhav T.,  Chang T.-C.,  Dor{\'{e}} O.,   Hirata C.~M.,  2016, \mn@doi [ApJ] {10.3847/0004-637X/826/2/116}, 826, 116

\bibitem[\protect\citeauthoryear{Voytek, Natarajan, J{\'{a}}uregui~Garc{\'{i}}a, Peterson  \& L{\'{o}}pez-Cruz}{Voytek et~al.}{2014}]{voytek2014probing}
Voytek T.~C.,  Natarajan A.,  J{\'{a}}uregui~Garc{\'{i}}a J.~M.,  Peterson J.~B.,   L{\'{o}}pez-Cruz O.,  2014, \mn@doi [ApJ] {10.1088/2041-8205/782/1/L9}, 782, L9

\bibitem[\protect\citeauthoryear{Zhang, Yue, Shi, Wu  \& Chen}{Zhang et~al.}{2023}]{2023ApJ...945..109Z}
Zhang X.,  Yue B.,  Shi Y.,  Wu F.,   Chen X.,  2023, \mn@doi [ApJ] {10.3847/1538-4357/acb6fe}, 945, 109

\bibitem[\protect\citeauthoryear{Zhao et~al.,}{Zhao et~al.}{2025}]{SIGMA_RAA}
Zhao F.,  et~al., 2025, \mn@doi [Res. Astron. Astrophys.] {10.1088/1674-4527/adcb8d}, 25, 055011

\bibitem[\protect\citeauthoryear{Zheng, Wu, Johnston-Hollitt, Gu  \& Xu}{Zheng et~al.}{2016}]{zheng2016}
Zheng Q.,  Wu X.-P.,  Johnston-Hollitt M.,  Gu J.-h.,   Xu H.,  2016, \mn@doi [ApJ] {10.3847/0004-637X/832/2/190}, 832, 190

\bibitem[\protect\citeauthoryear{Zheng et~al.,}{Zheng et~al.}{2017}]{zheng2017gsm2016}
Zheng H.,  et~al., 2017, \mn@doi [MNRAS] {10.1093/mnras/stw2525}, 464, 3486

\bibitem[\protect\citeauthoryear{de Lera~Acedo et~al.,}{de~Lera~Acedo et~al.}{2022}]{de2022reach}
de Lera~Acedo E.,  et~al., 2022, \mn@doi [Nat. Astron.] {10.1038/s41550-022-01709-9}, 6, 984

\makeatother
\end{thebibliography}
